\documentclass{ieeeaccess}
\usepackage{cite}
\usepackage{url}
\usepackage{amsmath,amssymb,amsfonts}
\usepackage{algorithmic}
\usepackage{graphicx}
\usepackage[caption=false]{subfig}
\usepackage{enumitem}
\setlist[description]{style=standard, leftmargin=1.5cm, labelsep=1em}
\usepackage{textcomp}
\usepackage{makecell}

\let\accessyear\year
\expandafter\let\expandafter\year\csname tex_year:D\endcsname
\usepackage{tikz}
\usetikzlibrary{arrows.meta,shapes.geometric}
\let\year\accessyear

\definecolor{accessblue}{cmyk}{1,0.3,0,0.2}
\definecolor{greycolor}{cmyk}{0,0,0,.8}
\definecolor{black}{cmyk}{0,0,0,1}
\def\BibTeX{{\rm B\kern-.05em{\sc i\kern-.025em b}\kern-.08em
    T\kern-.1667em\lower.7ex\hbox{E}\kern-.125emX}}

\def\xfigwd{\columnwidth}
\makeatletter
\newif\if@biographyTOCentrynotmade
\@biographyTOCentrynotmadetrue
\@ifundefined{c@biography}{}{}
\makeatother
\input{t1ptm.fd}
\DeclareFontShape{T1}{ptm}{n}{n}{<->ssub * ptm/m/n}{}

\begin{document}
\history{Date of publication xxxx 00, 0000, date of current version xxxx 00, 0000.}
\doi{10.1109/ACCESS.2017.DOI}

\title{Learning-Driven Energy--Latency Trade-off for Task Offloading in IoT-Fog-Cloud Networks}

\author{\uppercase{Mohammed A. Alshahrani}\authorrefmark{1,2},
\uppercase{Ahmad Adnan Qidan}\authorrefmark{1}, \IEEEmembership{Member, IEEE},
\uppercase{Taisir E. H. El-Gorashi}\authorrefmark{1}, and
\uppercase{Jaafar M. H. Elmirghani}\authorrefmark{1}, \IEEEmembership{Fellow, IEEE}}

\address[1]{Department of Engineering, King's College London, London WC2R 2LS, U.K.}
\address[2]{Department of Computer Engineering, College of Computer Science, King Khalid University, Abha 61421, Saudi Arabia}

%\tfootnote{This work was supported by.....}

\markboth
{Alshahrani \headeretal: Learning-Driven Energy--Latency Trade-off for Task Offloading in IoT-Fog-Cloud Networks}
{Alshahrani \headeretal: Learning-Driven Energy--Latency Trade-off for Task Offloading in IoT-Fog-Cloud Networks}

\corresp{Corresponding author: Mohammed A. Alshahrani (e-mail: mohammed.alshahrani@kcl.ac.uk).}

\begin{abstract}
The growth of the Internet of Things (IoT) generates computation tasks that require intensive processing and low latency. Fog computing allows each task to be processed locally, at a fog node or in the cloud, each with a different power consumption and latency. This paper investigates energy- and latency-aware task offloading in an IoT fog-cloud architecture built over a passive optical network (PON). First, a mixed integer linear programming (MILP) model is developed to minimise total power consumption, end-to-end latency, or a weighted sum of both across five processing tiers. The model includes the power and latency of the access, metro and core networks. The model provides the optimal placement, but it requires full network knowledge and must be solved again whenever the traffic changes. Second, the problem is reformulated as a sequential Markov decision process (MDP), and two reinforcement learning (RL) agents based on Q-learning and deep Q-learning are proposed to offload tasks without solving the MILP. The agents are evaluated against the MILP and cloud-only processing under three objectives and three network sizes. For a single device, both agents achieve near-optimal placements under the energy and latency objectives. For five and ten devices, deep Q-learning remains near-optimal under all three objectives, with a mean gap of less than 1\%, whereas Q-learning exhibits a mean gap of 4--68\%. Compared with cloud-only processing, deep Q-learning reduces power consumption by up to 86\% with ten devices, and at low and medium workloads, the trade-off objective reduces power by at least 32\% and latency by at least 59\% simultaneously.
\end{abstract}

\begin{keywords}
Deep reinforcement learning, energy efficiency, fog computing, Internet of Things (IoT), latency, mixed integer linear programming (MILP), passive optical network (PON), Q-learning, task offloading.
\end{keywords}

\titlepgskip=-15pt

\maketitle

\section{Introduction}
\label{sec:intro}

\PARstart{T}{he} Internet of Things (IoT) connects billions of devices, such as surveillance cameras, environmental sensors and healthcare monitors, to the Internet. The number of connected IoT devices reached an estimated 21.1 billion in 2025 and is expected to grow to about 39 billion by 2030~\cite{IoTAnalytics2025_21_1B}. Many of these devices generate continuous data streams that need heavy processing and quick responses. A video camera, for example, produces a constant uplink stream that must be analysed without long waiting times. IoT devices have limited processing power, so their tasks are often sent to remote cloud data centres. This data must cross the access, metro and core networks before it reaches the cloud. As the number of devices grows, this traffic causes network congestion and high latency~\cite{imran2020grand,qidan2025bia}.

Energy consumption is a second concern. Information and communication technology (ICT) could account for up to 12\% of global emissions by 2030, and cloud data centres are a major part of this share~\cite{albreem2021green,popli2021comprehensive}. The network itself also consumes a large amount of power. Networking equipment such as routers and switches draws a high share of its maximum power even at low load~\cite{chabarek2008power,mahadevan2009power}. As a result, each network segment that a task crosses adds to the total power, even when the traffic is small~\cite{Jalali2016FogComputing}. Sending all IoT data to the cloud therefore wastes energy in the network as well as in the data centre.

In addition, many IoT applications, such as video surveillance and autonomous vehicles, have strict latency requirements and need their data to be processed within a short time~\cite{shi2016edge}. End-to-end latency includes processing, propagation and queueing components, together with the time needed to send the data over each link~\cite{kurose2013computer,bertsekas1992data}. Among these components, queueing delay depends most strongly on the load. When many flows share the same node, its queue grows and the latency rises sharply. The place where each task is processed therefore has a direct effect on the latency.

Fog computing reduces these problems by placing processing resources between IoT devices and the cloud~\cite{mahmud2020application,chiang2016fog}. A task can then run on the device, at a fog node in the access or metro network, or in the cloud. Fog and cloud resources can also work together, so that heavy tasks still reach the cloud when needed~\cite{faraji2020dynamic}. Several studies have shown that fog processing can reduce both energy consumption and latency. An energy-aware service placement technique in~\cite{vadde2022energy} reduced the energy consumption by 31\% on average in the iFogSim simulator, while a data-driven caching approach in~\cite{lawal2023leveraging} reduced the latency by up to 84\%. Passive optical networks (PONs) are well suited to this design. They offer high capacity and low power in the access network, and their optical network units (ONUs) and optical line terminals (OLTs) can host fog servers~\cite{baliga2010green}.

Fog resources have their own limits. Each processing tier has a different energy cost and latency. Tiers close to the devices reduce network traffic and latency, but their servers have limited capacity and lower energy efficiency. The cloud has large capacity and efficient servers, but reaching it uses more network equipment and adds latency. Placing a task too far from its source wastes network power and increases latency, while placing too many tasks at a small fog node overloads it~\cite{mahmud2020application}. The choice of processing tier for each task is therefore a trade-off between energy and latency, under the capacity limits of each tier. This choice must also be made again whenever the traffic changes.

Mixed integer linear programming (MILP) is widely used to study this placement problem. In~\cite{skarlat2017optimized}, IoT service placement in fog networks was formulated as an integer linear program. In~\cite{yosuf2020energy}, the power consumption of distributed IoT processing was minimised over a fog architecture with a PON access network. The placement of virtual machines was optimised in~\cite{Alharbi2020VMPlacement} over an end-to-end cloud-fog architecture that covers the access, metro and core networks. More recently, a binary integer linear program was developed in~\cite{Kouloumpris2024Optimization} to allocate tasks across edge, hub and cloud devices, minimising either the latency or the energy consumption. This formulation was later adapted in~\cite{Kouloumpris2026Reliability} to optimise reliability and latency together. In~\cite{Xu2024TransEdge}, task offloading in an edge-cloud transportation system was formulated as a MILP that minimises the response latency. These studies give optimal placements, which can serve as a reference for other methods.

MILP-based studies still leave important issues open. Most of them minimise energy or latency separately, and few of them count the power of the access, metro and core networks together with the processing power. In addition, MILP needs full and exact knowledge of the network, and its solving time grows quickly with the number of devices and nodes~\cite{elgamal2023ai,liu2020efficient,qidan2026dynamic}. This makes it hard to use in large networks, where the decision must be repeated each time the traffic changes. Heuristic methods have been proposed for real-time operation, as in~\cite{MdIsa2020Healthcare,Alwabel2024Deadline}, but they rely on fixed rules built for the studied scenario.

Reinforcement learning (RL) offers another way to make these decisions. An RL agent learns a policy through trial and error. It observes the state of its environment, takes an action and receives a reward, without needing a full model of the system~\cite{SuttonBarto2018}. Deep reinforcement learning (DRL) replaces the value table of classical RL with a neural network, which allows the agent to handle larger state spaces~\cite{arulkumaran2017deep}. Once trained, an agent selects an action quickly, without solving an optimisation problem at each decision interval~\cite{mao2017survey,hamad2026two}. RL and DRL have been applied to many resource allocation problems in fog and cloud computing~\cite{alsadie2024comprehensive,Chhabra2025Review}.

Task offloading is one of these problems. In~\cite{Hu2021PowerIoT}, the tasks of a power IoT system were either processed locally or offloaded to edge servers, and a deep Q-learning algorithm made the scheduling decisions based on the reduction in latency and energy. In~\cite{Cheng2022D3QN}, a weighted latency and energy problem was formulated for industrial IoT and solved with a double-dueling deep Q-network. In~\cite{Benaboura2025DQN}, a deep Q-network was used to balance latency and energy consumption in an IoT-fog-cloud system that includes optical networks, and it was compared with the optimal strategy and with heuristic methods. More recently, a federated deep Q-network was proposed in~\cite{Xiao2025Federated} to reduce the energy consumption of the devices under task deadlines in a three-tier edge network. In~\cite{Mikavica2025Adaptive}, a Q-learning framework was developed to reduce the energy consumption and latency of fog nodes in a fog-cloud environment. A multi-agent DRL method was proposed in~\cite{Ali2025MATD3} to reduce the latency and energy consumption of cooperating fog nodes. Other studies have used DRL to reduce latency or energy in edge and fog systems~\cite{tang2020deep,chen2018optimized,chen2020decentralized}, and a recent review of DRL for task offloading in fog computing is given in~\cite{Ali2025Analysis}.

These learning-based studies have three limits. First, most of them target a single objective or consider only two or three processing tiers. Second, most of them ignore the power consumed by the access, metro and core networks. Third, few of them compare the learned policy with an optimal benchmark, so its distance from the optimum remains unknown.

To date, no study has jointly minimised power consumption and end-to-end latency across all processing tiers of a PON-based IoT-fog-cloud network while counting the network power of the access, metro and core segments, as earlier work on this network considered power consumption only~\cite{Alshahrani2024ICTON}. In addition, RL agents for such networks are rarely compared with the optimal MILP solution of the same problem. This paper addresses these gaps. It enforces link and processing capacity limits and proposes RL agents that make the offloading decision without solving the MILP.

The main contributions of this paper are as follows:

\begin{itemize}
    \item \textit{Problem formulation:} A joint energy- and latency-aware task-offloading problem is formulated as a MILP model for a PON-based IoT-fog-cloud network. The model builds on the energy-only model in~\cite{yosuf2020energy} by adding end-to-end latency as a second objective and a weighted trade-off between the two. It captures five processing tiers (IoT device, ONU, OLT, metro switch, and cloud data centre), the network power of the access, metro, and IP over wavelength division multiplexing (WDM) core networks, and link and processing capacity limits. The non-linear M/M/1 queueing delay is linearised using a lookup table and big-M constraints.
    \item \textit{Learning-based solution:} The offloading problem is reformulated as a sequential Markov decision process (MDP), in which the tasks of the IoT devices are placed one at a time. The state tracks the remaining capacity at each tier, action masking prevents infeasible placements, and the reward measures each placement against the cloud-only baseline. On this MDP, two agents are designed, Q-learning-based task offloading (QL-TO) and deep Q-learning-based task offloading (DQL-TO), which make offloading decisions without solving the MILP.
    \item \textit{Performance evaluation:} Both agents are evaluated against the optimal MILP solution and cloud-only processing under three objectives (energy, latency, and the energy-latency trade-off) and different network sizes. This comparison measures the gap between the learned policies and the optimum, which most learning-based offloading studies do not report.
\end{itemize}

The rest of this paper is organised as follows. Section~\ref{sec:model} presents the considered PON-based IoT-fog-cloud architecture. Section~\ref{sec:milp} presents the MILP model for energy-efficient low-latency task offloading. Section~\ref{sec:rl} presents the RL framework and the two agents, QL-TO and DQL-TO. Section~\ref{sec:results} describes the simulation setup and evaluates the performance of the MILP-TO, QL-TO and DQL-TO approaches. Finally, Section~\ref{sec:conclusion} concludes the paper.

% ===================================================================
% Section II: System Model
% ===================================================================

\section{PON-Based IoT-Fog-Cloud Architecture}
\label{sec:model}

A hierarchical IoT-fog-cloud architecture is considered, which supports energy and latency-aware task offloading. The architecture, illustrated in Fig.~\ref{Archic}, includes both communication and processing resources across the access, metro, core, and data centre layers as follows:

\begin{figure}[!t]
    \centering
    \includegraphics[width=\columnwidth, trim={0.5cm 0.5cm 0.5cm 0.5cm}, clip]{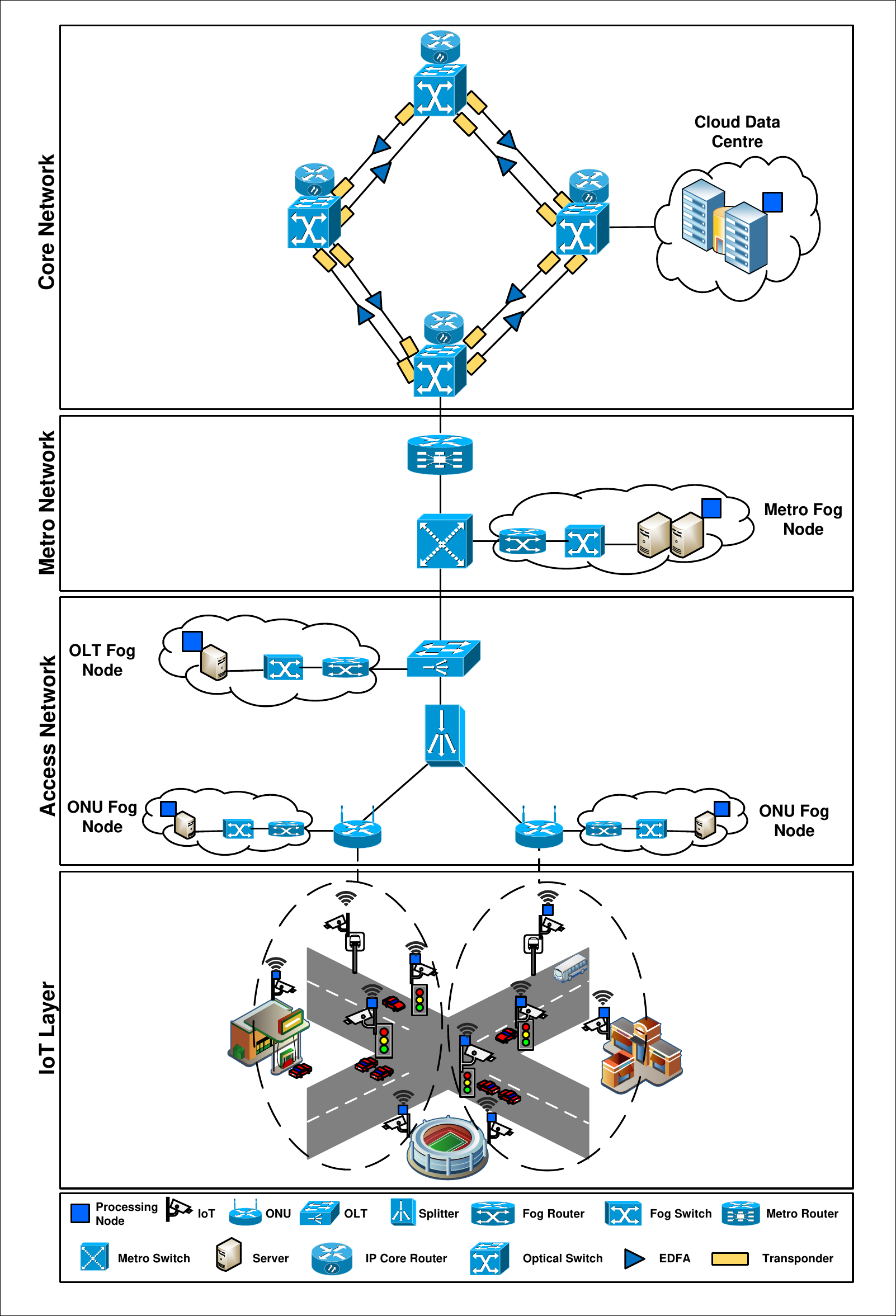}
    \caption{PON-based hierarchical IoT-fog-cloud architecture for task offloading.}
    \label{Archic}
\end{figure}

\begin{enumerate}
    \item \textbf{IoT Layer:} This layer consists of IoT devices, such as closed-circuit television (CCTV) cameras and sensors, continuously generating data. Given their limited processing capabilities, these devices primarily act as data sources located at the network edge, while only supporting lightweight local computation when needed~\cite{dautov2020stream}.

    \item \textbf{Access Network Layer:} This layer aggregates data from IoT devices using ONUs and OLTs. As part of PON architecture, ONUs and OLTs enable high-speed, energy-efficient transport of traffic from IoT devices towards upper network layers~\cite{baliga2010green}.

    \item \textbf{Metro Network Layer:} Positioned between the access and core networks, this layer handles large traffic volumes and supports low-latency regional aggregation through Metro Routers (MRs) and Metro Switches (MSs). It aggregates the traffic of multiple access segments~\cite{castro2023scalable}.

    \item \textbf{Core Network Layer:} This layer provides wide-area transport between the metro domain and distributed data centres. The core is modelled as an IP-over-WDM (IP/WDM) network comprising two layers: (i) an IP layer, where an IP core router at each node aggregates traffic arriving from metro routers, and (ii) an optical layer that interconnects IP routers using WDM transport with optical switching and transport elements (e.g., transponders, erbium-doped fibre amplifiers (EDFAs), and regenerators)~\cite{elmirghani2018greentouch,lawey2014distributed}.

    \item \textbf{Fog and Cloud Data Centres:} Fog nodes and cloud data centres offer diverse processing resources with different capabilities and proximities to data sources~\cite{vijarania2023energy}. Fog nodes, positioned closer to IoT devices, support intermediate processing that can reduce the amount of traffic forwarded to the cloud, which improves the latency and lowers the transport power consumption. Cloud data centres are accessed via the core network and provide substantial computational capacity for more intensive workloads and large-scale analytics.
\end{enumerate}

A capacitated design is considered, where each processing node is equipped with a single server, and no additional capacity can be activated at runtime. This reflects short-term operational conditions where the infrastructure is already deployed and the available processing resources are fixed~\cite{yosuf2020energy}.

% ===================================================================
% Section III: MILP-Based Task Offloading
% ===================================================================

\section{MILP Model for Energy-Efficient Low-Latency Task Offloading}
\label{sec:milp}

In this section, the task-offloading problem is formulated as a MILP model, referred to as MILP-based task offloading (MILP-TO), for the considered PON-based IoT-fog-cloud architecture (Fig.~\ref{Archic}). The model jointly minimises total power consumption and total end-to-end latency. It does so by optimising task placement across candidate processing nodes and routing of the resulting traffic flows across the access, metro, and core layers. All decisions are subject to link and CPU capacity constraints. Each IoT task demand is represented by the tuple $D(PD_s, BD_s)$, where $PD_s$ denotes the required processing demand in million instructions per second (MIPS), and $BD_s$ denotes the associated traffic rate in megabits per second (Mb/s).

Let \( IOT \subset N \) denote the subset of network nodes corresponding to IoT devices, and let \( SN \subseteq IOT \) identify the subset of IoT devices that act as source nodes generating task demands. A subset of nodes \( PN \subset N \) is designated as processing nodes, each characterised by a maximum available computational capacity expressed in MIPS. Each network link \((x,y)\) where \(x \in N\) and \(y \in N_x\) provides a maximum capacity measured in Mb/s.

\subsection{Notation and Model Parameters}
The sets, parameters and variables of the optimisation model are defined as follows:

\begin{description}[style=nextline]
\scriptsize
\item[\textbf{Sets:}]
\item[$N$] Set of all nodes in the IoT-fog-cloud network.
\item[$N_x$] Set of neighbouring nodes directly connected to node $x$, $\forall x \in N$.
\item[$CN$] Set of IP/WDM core network nodes, where $CN \subset N$.
\item[$DC$] Set of cloud data centre nodes, where $DC \subset N$.
\item[$MR$] Set of metro router ports, where $MR \subset N$.
\item[$MS$] Set of metro switch nodes, where $MS \subset N$.
\item[$OLT$] Set of OLT nodes, where $OLT \subset N$.
\item[$ONU$] Set of ONU nodes, where $ONU \subset N$.
\item[$IOT$] Set of IoT devices, where $IOT \subset N$.
\item[$SN$] Set of IoT source nodes generating task demands, where $SN \subseteq IOT$.
\item[$PN$] Set of processing nodes, where $PN \subset N$ and $PN = IOT \cup ONU \cup OLT \cup MS \cup DC$.
\item[$ARR$] Set of arrival-rate classes used for queueing-delay lookup.
\item[$SRR$] Set of service-rate classes used for queueing-delay lookup.

\item[\textbf{Parameters:}]
\item[$\rho^{\text{core}}$] Power Usage Effectiveness (PUE) of an IP/WDM core network node.
\item[$RE$] Energy consumed per bit by a router port in the core network.
\item[$RIP$] Idle power consumption of a router port in the core network.
\item[$TE$] Energy consumed per bit by a transponder in the core network.
\item[$TIP$] Idle power consumption of a transponder in the core network.
\item[$EE$] Energy consumed per bit by an EDFA in the core network.
\item[$EIP$] Idle power consumption of an EDFA in the core network.
\item[$A_{x,y}$] Number of EDFAs deployed on the fibre link between core nodes (\(x\),\(y\)), where \(x \in CN\) and \(y \in (N_x \cap CN)\).
\item[$OSE$] Energy consumed per bit by an optical switch in the core network.
\item[$OSIP$] Idle power consumption of an optical switch in the core network.
\item[$GE$] Energy consumed per bit by a regenerator in the core network.
\item[$GIP$] Idle power consumption of a regenerator in the core network.
\item[$R_{x,y}$] Number of locations where regenerators are deployed between core nodes \((x,y\)), where \(x \in CN\) and \(y \in (N_x \cap CN)\).
\item[$\rho^{\text{DC}}$] PUE of the cloud data centre for processing and networking equipment.
\item[$\rho^{\text{metro}}$] PUE of metro nodes for processing and networking equipment.
\item[$MRE$] Energy consumed per bit by a metro router.
\item[$MRIP$] Idle power consumption of a metro router.
\item[$MSE$] Energy consumed per bit by a metro switch.
\item[$MSIP$] Idle power consumption of a metro switch.
\item[$RF$] Redundancy factor for metro router ports.
\item[$\rho^{\text{ONU}}$] PUE of an ONU for processing and networking equipment.
\item[$\rho^{\text{OLT}}$] PUE of an OLT for processing and networking equipment.
\item[$OTE$] Energy consumed per bit by an OLT router port in the PON.
\item[$OTIP$] Idle power consumption of an OLT router port in the PON.
\item[$OE$] Energy consumed per bit by an ONU in the PON.
\item[$OIP$] Idle power consumption of an ONU in the PON.
\item[$IE$] Energy consumed per bit by the WiFi interface of an IoT device.
\item[$IIP$] Idle power consumption of the WiFi interface of an IoT device.
\item[$EPI_d$] Energy consumed per instruction by processing node \(d \in PN\).
\item[$IP_d$] Idle power consumption of processing node \(d \in PN\).
\item[$CAP_d$] Maximum processing capacity available at device \(d \in PN\).
\item[$AS_d$] Maximum number of servers available at processing node \(d \in PN\).
\item[$PD_s$] Processing demand of IoT source node \(s \in SN\).
\item[$BD_s$] Traffic demand of IoT source node \(s \in SN\).
\item[$C_{x,y}$] Link capacity between nodes (\(x\),\(y\)), where \(x \in N\) and \(y \in N_x\).
\item[$BW$] Wavelength data rate.
\item[$NW$] Number of wavelengths per fibre in the core network.
\item[$U$] Number of sub-tasks into which an IoT task can be split.
\item[$\kappa$] Number of MIPS required to process 1 Mb of traffic.
\item[$K$] Sufficiently large number.
\item[$\phi$] Fraction of the equipment's idle power allocated to the application.
\item[$H_{\nu,\psi}$] Queueing delay for arrival-rate class $\nu \in ARR$ and service-rate class $\psi \in SRR$, from a lookup table.
\item[$\psi_x$] Service-rate class of node $x \in N$, where $\psi_x \in SRR$.
\item[$\mu_x$] Service rate of node $x \in N$.

\item[\textbf{Variables:}]
\item[$T^{s,d}$] Traffic demand between IoT source node \(s \in SN\) and processing node \(d \in PN\).
\item[$T^{s,d}_{x,y}$] Portion of traffic flow between IoT source node \(s \in SN\) and processing node \(d \in PN\) that traverses the link between nodes (\(x\),\(y\)) where \(x \in N\) and \(y \in N_x\).
\item[$T_x$] Total traffic aggregated at node $x \in N$.
\item[$M_x$] Binary variable, $M_x = 1$ if network node $x \in N$ is activated, otherwise $M_x = 0$.
\item[$\gamma^{s,d}$] Processing demand of IoT source node \(s \in SN\) allocated to processing node \(d \in PN\).
\item[$\Delta^{s,d}$] Binary variable, $\Delta^{s,d} = 1$ if the processing demand of node \(s \in SN\) is assigned to node \(d \in PN\), otherwise $\Delta^{s,d} = 0$.
\item[$\Delta^d$] Binary variable, $\Delta^d = 1$ if processing node \(d \in PN\) is activated, otherwise $\Delta^d = 0$.
\item[$NS_d$] Number of processing servers activated at node \(d \in PN\).
\item[$W_{x,y}$] Number of wavelengths activated on the core fibre link \((x,y)\), where $x \in CN$ and $y \in (N_x \cap CN)$.
\item[$F_{x,y}$] Number of fibres used on the core fibre link \((x,y)\), where $x \in CN$ and $y \in (N_x \cap CN)$.
\item[$AR_x$] Number of active aggregation router ports at core node \(x\), where \(x \in CN\).
\item[$Z^{s,d}_{x,y}$] Binary variable, $Z^{s,d}_{x,y} = 1$ if traffic from source node \(s \in SN\) to device \(d \in PN\) traverses the link between nodes $x$ and $y$, where \(x \in N\) and \(y \in N_x\), otherwise $Z^{s,d}_{x,y} = 0$.
\item[$\tau_x$] Node-level (mean) queueing delay at node $x \in N$, obtained from the lookup table.
\item[$\tau^{s,d}_{x,y}$] Queueing delay at node $y$ for flow $(s,d)$ when link $(x,y)$ is used, where $s \in SN$, $d \in PN$, $x \in N$, and $y \in N_x$.
\item[$\tau_{s,d}$] End-to-end latency of the flow from source node \(s \in SN\) to processing node \(d \in PN\).
\item[$\tau^{\text{prop}}_{s,d}$] Propagation delay of the route from source node \(s \in SN\) to processing node \(d \in PN\).
\item[$\tau^{\text{proc}}_{s,d}$] Queueing delay at the server of processing node \(d \in PN\) for the task of source node \(s \in SN\).
\item[$TL$] Total latency of all flows in the network.
\item[$\lambda_x$] Overall arrival rate of traffic at node \(x \in N\).
\item[$I_{x,\nu}$] Arrival rate indicator for node $x \in N$, $I_{x,\nu}=1$ if the arrival rate of node $x$ matches rate $\nu \in ARR$, otherwise $I_{x,\nu}=0$.
\end{description}

\subsection{Model Objective Functions}

\subsubsection{Energy-Efficient Task Offloading}
\begin{figure}[!t]
    \centering
    \includegraphics[width=0.5\columnwidth, trim={0.2cm 0.2cm 0.2cm 0.2cm}, clip]{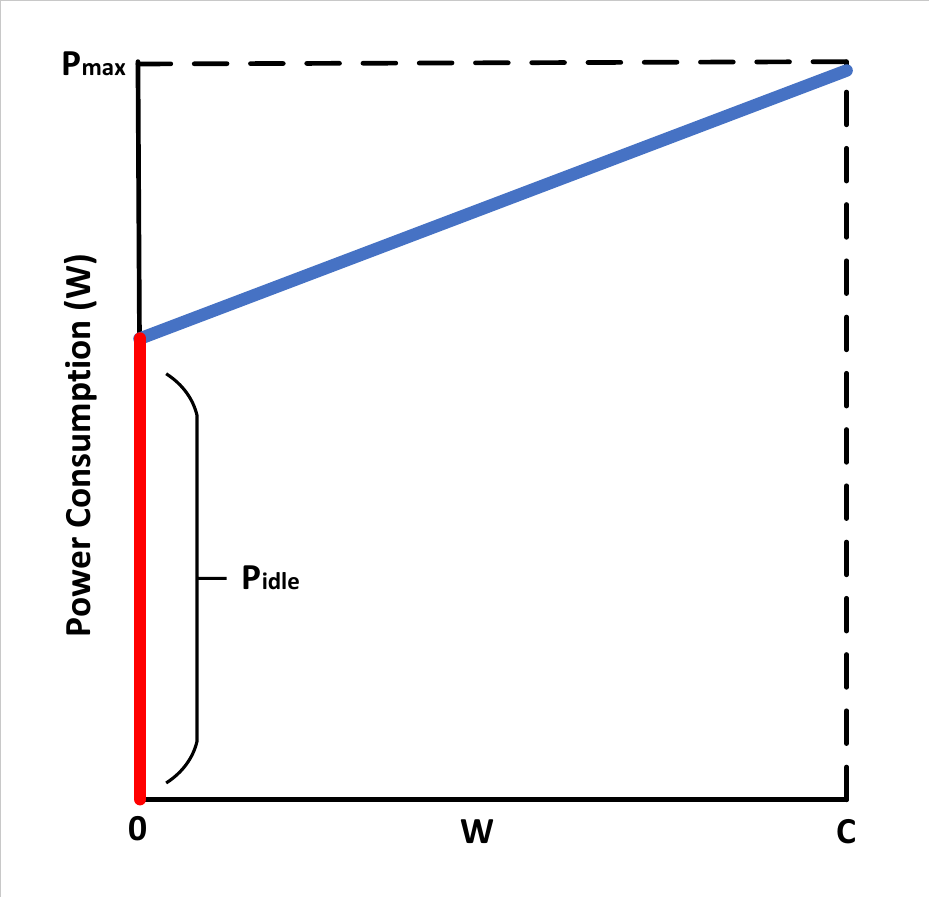}
    \caption{Linear power profile showing the idle power consumption.}
    \label{fig:linear_power_profile}
\end{figure}

The energy efficient task offloading objective aims to minimise the total power consumption ($TPC$) of the considered IoT-fog-cloud architecture, including both networking and processing equipment across all layers. The power consumption of each networking and processing node is modelled with a widely adopted linear power profile with an idle component and a load-proportional component as illustrated in Fig.~\ref{fig:linear_power_profile}~\cite{vishwanath2014modeling,chabarek2008power,mahadevan2009power}. For a device with capacity $C$ (in b/s for networking devices or MIPS for processing devices) and allocated load $\omega$, the power consumption is:
\begin{equation}
\label{eq:linear_power}
P = P_{\mathrm{idle}} + \omega \left(\frac{P_{\max}-P_{\mathrm{idle}}}{C}\right)
\end{equation}
where $P_{\mathrm{idle}}$ is the idle power of an active device, and $P_{\max}$ is its power at full utilisation ($\omega=C$). The slope term is therefore an energy per bit for networking devices and an energy per instruction for processing devices, and these values are used in the $TPC$ expressions below.

Shared devices, such as the OLT, the metro devices and the core network, serve many users and applications at the same time. Therefore, only a fraction $\phi$ of their idle power is allocated to the IoT application, and $\phi$ appears in the idle-power terms of the $TPC$ expressions below. Without this fraction, the power of offloading to remote tiers would be greatly overestimated.

The objective is therefore:
\begin{equation}
\label{eq:ObjEnergy}
\text{Minimise} \quad TPC
\end{equation}
The total power consumption is composed of:

\paragraph{The Core Network power consumption}
The power consumption within the core network arises from router ports, transponders, EDFAs, optical switches, and regenerators as follows:

1) Router Ports power consumption (RNP):
\begin{equation}
\label{eq:CoreRouterPorts}
\begin{aligned}
\text{RNP} = {} & \rho^{\text{core}} \biggl( \sum_{x \in CN} \text{RE}\, T_x \\
& + \sum_{x \in CN} \phi\, \text{RIP}\, \text{AR}_x \\
& + \sum_{x \in CN} \sum_{y \in (N_x \cap CN)} \phi\, \text{RIP}\, W_{x,y} \biggr)
\end{aligned}
\end{equation}

2) Transponders power consumption (TNP):
\begin{equation}
\label{eq:CoreTransponders}
\begin{aligned}
\text{TNP} = {} & \rho^{\text{core}} \biggl( \sum_{x \in CN} \text{TE}\, T_x \\
& + \sum_{x \in CN} \sum_{y \in (N_x \cap CN)} \phi\, \text{TIP}\, W_{x,y} \biggr)
\end{aligned}
\end{equation}

3) EDFAs power consumption (ENP):
\begin{equation}
\label{eq:CoreEDFA}
\begin{aligned}
\text{ENP} = {} & \rho^{\text{core}} \biggl( \sum_{x \in CN} \text{EE}\, T_x \\
& + \sum_{x \in CN} \sum_{y \in (N_x \cap CN)} \phi\, \text{EIP}\, A_{x,y}\, F_{x,y} \biggr)
\end{aligned}
\end{equation}

4) Optical Switches power consumption (OSNP):
\begin{equation}
\label{eq:CoreOS}
\begin{aligned}
\text{OSNP} = {} & \rho^{\text{core}} \biggl( \sum_{x \in CN} \text{OSE}\, T_x \\
& + \sum_{x \in CN} \phi\, \text{OSIP}\, M_x \biggr)
\end{aligned}
\end{equation}

5) Regenerators power consumption (RENP):
\begin{equation}
\label{eq:CoreRE}
\begin{aligned}
\text{RENP} = {} & \rho^{\text{core}} \biggl( \sum_{x \in CN} \text{GE}\, T_x \\
& + \sum_{x \in CN} \sum_{y \in (N_x \cap CN)} \phi\, \text{GIP}\, R_{x,y}\, W_{x,y} \biggr)
\end{aligned}
\end{equation}
In~\eqref{eq:CoreRouterPorts}--\eqref{eq:CoreRE}, each component has a traffic-proportional term and an idle term. The idle term scales with the number of active ports $AR_x$, wavelengths $W_{x,y}$, fibres $F_{x,y}$, amplifiers $A_{x,y}$ and regenerators $R_{x,y}$, or with the activation of the node ($M_x=1$), and only the fraction $\phi$ of the idle power is allocated to the application. All terms are multiplied by $\rho^{\text{core}}$, the power usage effectiveness (PUE) of the core nodes. The PUE is the ratio of the total facility power to the ICT equipment power, and it captures overheads such as cooling and power delivery~\cite{GreenGridPUE2012}.

\paragraph{Metro Network power consumption (MNP)}
The power consumption in the metro network arises from routers and switches as follows:
\begin{equation}
\label{eq:MetroPower}
\begin{aligned}
\text{MNP} = {} & \rho^{\text{metro}} \biggl( RF \sum_{x \in MR} \text{MRE}\, T_x \\
& + RF \sum_{x \in MR} \phi\, \text{MRIP}\, M_x \\
& + \sum_{x \in MS} \text{MSE}\, T_x \\
& + \sum_{x \in MS} \phi\, \text{MSIP}\, M_x \biggr)
\end{aligned}
\end{equation}

\paragraph{Access Network power consumption (ANP)}
The access network power consumption arises from OLTs and ONUs as follows:
\begin{equation}
\label{eq:AccessPower}
\begin{aligned}
\text{ANP} = {} & \rho^{\text{OLT}} \biggl( \sum_{x \in OLT} \text{OTE}\, T_x \\
& + \sum_{x \in OLT} \phi\, \text{OTIP}\, M_x \biggr) \\
& + \rho^{\text{ONU}} \biggl( \sum_{x \in ONU} \text{OE}\, T_x \\
& + \sum_{x \in ONU} \text{OIP}\, M_x \biggr)
\end{aligned}
\end{equation}
Equations~\eqref{eq:MetroPower} and~\eqref{eq:AccessPower} follow the same structure as the core network, where $RF$ accounts for the redundant metro router ports. No fraction $\phi$ is applied to the ONUs and IoT devices, as they serve only the IoT application.

\paragraph{IoT Devices power consumption (IoTNP)}
For IoT devices, the power consumption of their WiFi modules is considered:
\begin{equation}
\label{eq:IoTPower}
\text{IoTNP} = \sum_{x \in IOT} \text{IE} \; T_x + \sum_{x \in IOT} \text{IIP} \; \text{M}_x
\end{equation}

\paragraph{Processing Power Consumption}
The processing power consists of the power consumption of processing nodes across all the layers (IoT, Access Fog, Metro Fog, and DC).

1) IoT Processing Power Consumption (IoTPP):
\begin{equation}
\label{eq:IoTProcessing}
\begin{aligned}
\text{IoTPP} = &\sum_{s \in SN} \sum_{d \in IOT} \text{EPI}_d \; \gamma^{s,d} \\
&+ \sum_{d \in IOT} \text{IP}_d \; \text{NS}_d
\end{aligned}
\end{equation}

2) ONU Processing power consumption (ONPP):
\begin{equation}
\label{eq:CFProcessing}
\begin{aligned}
\text{ONPP} = \rho^{\text{ONU}} \; \biggl( &\sum_{s \in SN} \sum_{d \in ONU} \text{EPI}_d \; \gamma^{s,d} \\
&+ \sum_{d \in ONU} \text{IP}_d \; \text{NS}_d \biggr)
\end{aligned}
\end{equation}

3) OLT Processing power consumption (OTPP):
\begin{equation}
\label{eq:AFProcessing}
\begin{aligned}
\text{OTPP} = \rho^{\text{OLT}} \; \biggl( &\sum_{s \in SN} \sum_{d \in OLT} \text{EPI}_d \; \gamma^{s,d} \\
&+ \sum_{d \in OLT} \text{IP}_d \; \text{NS}_d \biggr)
\end{aligned}
\end{equation}

4) Metro Fog processing power consumption (MPP):
\begin{equation}
\label{eq:MFProcessing}
\begin{aligned}
\text{MPP} = \rho^{\text{metro}} \; \biggl( &\sum_{s \in SN} \sum_{d \in MS} \text{EPI}_d \; \gamma^{s,d} \\
&+ \sum_{d \in MS} \text{IP}_d \; \text{NS}_d \biggr)
\end{aligned}
\end{equation}

5) Data Centre processing power consumption (DCPP):
\begin{equation}
\label{eq:DCProcessing}
\begin{aligned}
\text{DCPP} = \rho^{\text{DC}} \; \biggl( &\sum_{s \in SN} \sum_{d \in DC} \text{EPI}_d \; \gamma^{s,d} \\
&+ \sum_{d \in DC} \text{IP}_d \; \text{NS}_d \biggr)
\end{aligned}
\end{equation}
Equations~\eqref{eq:IoTProcessing}--\eqref{eq:DCProcessing} represent the processing (server) power consumption. Each equation includes a load-dependent term proportional to the allocated processing demand and an idle-power term associated with the number of activated servers at that tier. Facility overheads are captured using the appropriate PUE for access-fog (ONU/OLT), metro-fog (MS), and cloud data-centre processing, while IoT-side processing is accounted for without a PUE factor as there is no cooling requirement for them~\cite{arslan2012computing}.

The total power consumption $TPC$ in~\eqref{eq:ObjEnergy} is the sum of the network and processing power components in~\eqref{eq:CoreRouterPorts}--\eqref{eq:DCProcessing}.

\subsubsection{Low-Latency Task Offloading}
\begin{figure}[!t]
    \centering
    \includegraphics[width=0.7\columnwidth]{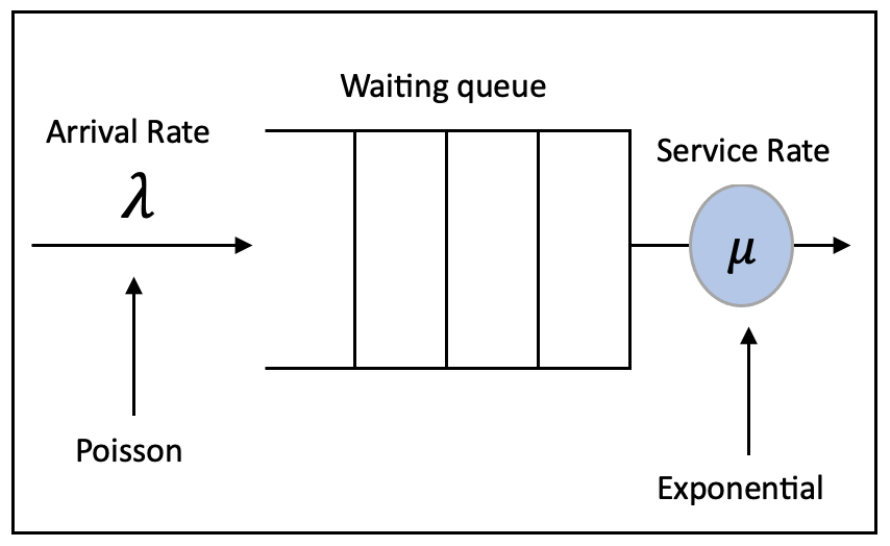}
    \caption{M/M/1 queue modelling node queueing behaviour.}
    \label{fig2}
\end{figure}

The objective of the low-latency task offloading model is to minimise the total latency (\(TL\)) in the network. End-to-end latency typically comprises processing, queueing, transmission and propagation delays~\cite{kurose2013computer,bertsekas1992data}. In this paper, the latency of a task includes all of these components. The propagation delay depends on the distance between the device and the selected processing node~\cite{alahmadi2020energy}. The other components are modelled with M/M/1 queues at each network node on the path of the task and at its processing server. The time that a task spends in each queue covers its waiting time and its service time, that is, the transmission delay over the link or the processing delay on the server. A task processed on its own device does not use the network and does not share a server with other tasks, so it meets no queue. Local execution is commonly modelled without a queue in the offloading literature~\cite{mao2017survey,Cheng2022D3QN}. Its latency is therefore taken as the reference value of zero, and the latency reported in this paper is the latency added by offloading. Therefore, the latency objective is expressed as:
\begin{equation}
\label{eq:ObjLatency}
\text{Minimise} \quad TL
\end{equation}
Here, \(TL\) is the total latency of all task flows, given in~\eqref{eq:TotalQL}. An M/M/1 queue is used to model the queueing behaviour of each node, as illustrated in Fig.~\ref{fig2}.

Arrivals to each node \(x \in N\) are modelled as a Poisson process, while service times follow an exponential distribution. Accordingly, the node-level queueing delay depends on the aggregate arrival rate $\lambda_x$ (the total traffic that reaches node $x$) and the service rate $\mu_x$. For an M/M/1 queue, the expected time in system is~\cite{bertsekas1992data}:
\begin{equation}
\label{eq:QueueDelay}
\tau_x = \frac{1}{\mu_x - \lambda_x}, \qquad \lambda_x < \mu_x .
\end{equation}
Here, $\mu_x$ is the interface bit rate of node $x$, and both rates are expressed in Mb/s with traffic counted in units of 1~Mbit, so that $\tau_x$ is obtained in seconds. A flow experiences this latency at each network node that it visits. The same expression is also used for the processing servers, as described below. Since \eqref{eq:QueueDelay} is nonlinear, it cannot be used directly in a MILP.

To solve this issue, a lookup table is used~\cite{al2019service}. The arrival rates and service rates are divided into a fixed set of classes. For each pair of classes, the queueing delay is calculated in advance from~\eqref{eq:QueueDelay} and stored in $H_{\nu,\psi}$. A binary variable then selects the arrival-rate class of each node, so the MILP reads an approximate latency from the table instead of calculating it directly.

A flow from source \(s\) to processing node \(d\) accumulates latency along its selected route. The end-to-end latency of flow \((s,d)\) and the total latency are therefore defined as:
\begin{equation}
\label{eq:TotalQL}
TL = \sum_{s \in SN} \sum_{d \in PN} \tau_{s,d}
\end{equation}
\begin{equation}
\label{eq:FlowQL}
\tau_{s,d} = \sum_{x \in N} \sum_{y \in N_x} \tau^{s,d}_{x,y} + \tau^{\text{prop}}_{s,d} + \tau^{\text{proc}}_{s,d}
\end{equation}
In \eqref{eq:FlowQL}, \(\tau^{s,d}_{x,y}\) denotes the queueing delay incurred at node \(y\) by flow \((s,d)\) when traversing link \((x,y)\). \(\tau^{\text{prop}}_{s,d}\) is the propagation delay of the route, calculated from the link lengths with a latency of 5~$\mu$s per km~\cite{alahmadi2020energy}. \(\tau^{\text{proc}}_{s,d}\) is the queueing delay at the server of \(d\). It is calculated from~\eqref{eq:QueueDelay} with the capacity \(CAP_d\) as the service rate and the total processing demand placed on \(d\) as the arrival rate, both in MIPS, with work counted in units of one million instructions. Both terms are zero when \(s\) does not send its task to \(d\).

\subsubsection{Energy-Efficient Low-Latency Task Offloading}
To investigate the trade-off between minimising power consumption and minimising latency, a multi-objective optimisation problem is formulated that minimises both. The objective function is given as:
\begin{equation}
\label{eq:MultiObj}
\text{Minimise} \quad \alpha \, \frac{TPC}{TPC^{\text{cloud}}} + \beta \, \frac{TL}{TL^{\text{cloud}}}
\end{equation}
Here, $TPC^{\text{cloud}}$ and $TL^{\text{cloud}}$ are the total power and the total latency when all tasks are processed in the cloud data centre at the same workload. Dividing by these values removes the units, so the two terms can be added. The weights $\alpha$ and $\beta$, with $\alpha + \beta = 1$, control the relative priority of power consumption and latency. The energy and latency objectives in~\eqref{eq:ObjEnergy} and~\eqref{eq:ObjLatency} correspond to $(\alpha,\beta) = (1,0)$ and $(0,1)$, respectively.

\subsection{Constraints}
\label{subsec:const}
The model is subject to the following constraints:

\begin{equation}
\label{eq:flow}
\sum_{y \in N_x} T^{s,d}_{x,y} - \sum_{y \in N_x} T^{s,d}_{y,x} =
\begin{cases}
\quad T^{s,d} & \text{if } x = s \\[1ex]
- T^{s,d} & \text{if } x = d \\[1ex]
0 & \text{otherwise}
\end{cases}
\end{equation}
\begin{equation*}
\forall\ s \in SN,\ d \in PN,\ s \neq d,\ x \in N
\end{equation*}
Constraint~\eqref{eq:flow} enforces flow conservation for each traffic demand. For any intermediate node, the total incoming traffic equals the total outgoing traffic.

\begin{equation}
\label{eq:ProcessingDemand}
\sum_{d \in PN} \gamma^{s,d} = \text{PD}_s \quad \forall s \in SN
\end{equation}
Constraint~\eqref{eq:ProcessingDemand} ensures that the total processing demand of each IoT source node is fully allocated to processing nodes.

\begin{equation}
\label{eq:ProcessingNode1}
\gamma^{s,d} \geq \Delta^{s,d} \quad \forall s \in SN, d \in PN
\end{equation}
\begin{equation}
\label{eq:ProcessingNode2}
\gamma^{s,d} \leq K \; \Delta^{s,d} \quad \forall s \in SN, d \in PN
\end{equation}
Constraints~\eqref{eq:ProcessingNode1} and \eqref{eq:ProcessingNode2} are used to ensure that the binary variable $\Delta^{s,d}$ = 1 if destination node $d \in PN$ is activated to host the processing demand of source node $s \in SN$.

\begin{equation}
\label{eq:TaskPlacement}
\sum_{d \in PN} \Delta^{s,d} \leq U \quad \forall s \in SN
\end{equation}
Constraint~\eqref{eq:TaskPlacement} limits the number of processing nodes serving a demand to $U$ nodes. When $U=1$, each processing demand must be assigned to one processing node only (i.e., no task splitting).

\begin{equation}
\label{eq:ServerActivation1}
NS_d \geq \sum_{s \in SN} \frac{\gamma^{s,d}}{\text{CAP}_d} \quad \forall d \in PN
\end{equation}
\begin{equation}
\label{eq:ServerActivation2}
NS_d \leq AS_d \quad \forall d \in PN
\end{equation}
Constraint~\eqref{eq:ServerActivation1} determines the number of servers that must be activated at a processing node to accommodate the total processing demand assigned to the node, given the per-server processing capacity $\text{CAP}_d$. Constraint~\eqref{eq:ServerActivation2} ensures that the number of activated servers at node $d \in PN$ does not exceed the maximum available number of servers $AS_d$. Here, $AS_d = 1$ for all processing nodes, as stated in Section~\ref{sec:model}.

\begin{equation}
\label{eq:ServerActivation3}
\sum_{s \in SN} \Delta^{s,d} \geq \Delta^{d} \quad \forall d \in PN
\end{equation}
\begin{equation}
\label{eq:ServerActivation4}
\sum_{s \in SN} \Delta^{s,d} \leq K\; \Delta^{d} \quad \forall d \in PN
\end{equation}
Constraints~\eqref{eq:ServerActivation3} and~\eqref{eq:ServerActivation4} are used to ensure that the binary variable $\Delta^{d} = 1$ if processing node $d \in PN$ is activated, otherwise $\Delta^{d} = 0$.

\begin{equation}
\label{eq:TrafficAggIoT}
\begin{aligned}
T_x = &\sum_{\substack{s \in SN \\ x = s}} \sum_{d \in PN} \sum_{y \in N_x} T^{s,d}_{x,y} \\
&+ \sum_{\substack{s \in SN \\ x \neq s}} \sum_{\substack{d \in PN \\ s \neq d}} \sum_{y \in N_x} T^{s,d}_{y,x} \qquad \forall x \in SN
\end{aligned}
\end{equation}
\begin{equation}
\label{eq:TrafficAggAccessMetroCloud}
T_x = \sum_{\substack{s \in SN \\ x \neq s}} \sum_{\substack{d \in PN \\ s \neq d}} \sum_{y \in N_x} T^{s,d}_{y,x}
\end{equation}
for all $x \in IOT \cup ONU \cup OLT \cup MS \cup MR \cup DC$.
\begin{equation}
\label{eq:TrafficAggCore}
\begin{aligned}
T_x &= \sum_{s \in SN} \sum_{\substack{d \in PN \\ s \neq d}} \sum_{\substack{y \in N_x \\ y \in (N_x \cap CN)}} T^{s,d}_{x,y} \qquad \forall x \in CN
\end{aligned}
\end{equation}
Constraint~\eqref{eq:TrafficAggIoT} calculates the traffic generated and received by an IoT node, where the first term accounts for the traffic it generates into the network when acting as a source, and the second term accounts for traffic received when it is selected as a processing destination for other sources. Constraint~\eqref{eq:TrafficAggAccessMetroCloud} calculates the total traffic received/traversing nodes in the access, metro, and data centre layers. Constraint~\eqref{eq:TrafficAggCore} calculates the traffic received/traversing each core node $x \in CN$.

\begin{equation}
\label{eq:NodeActivation1}
T_x \geq M_x \quad \forall x \in N
\end{equation}
\begin{equation}
\label{eq:NodeActivation2}
T_x \leq K \; M_x \quad \forall x \in N
\end{equation}
Constraints~\eqref{eq:NodeActivation1} and~\eqref{eq:NodeActivation2} are used to ensure that, the binary variable $M_x = 1$ if network node $x \in N$ is activated, otherwise $M_x = 0$.

\begin{equation}
\label{eq:TrafficDemandSatisfaction}
T^{s,d} = \text{BD}_s \; \Delta^{s,d} \quad \forall s \in SN, d \in PN
\end{equation}
Constraint~\eqref{eq:TrafficDemandSatisfaction} ensures that traffic from each source node $s \in SN$ is directed only to the processing node $d \in PN$ selected to host its processing demand.

\begin{equation}
\label{eq:LinkCapacity}
\begin{aligned}
&\sum_{s \in SN} \sum_{\substack{d \in PN \\ s \neq d}} T^{s,d}_{x,y} \leq C_{x,y} \\
&\forall x \in N,\ y \in N_x
\end{aligned}
\end{equation}
Constraint~\eqref{eq:LinkCapacity} ensures that the sum of the traffic flows traversing a link does not exceed its link capacity.

\begin{equation}
\label{eq:AggregationRouterPorts}
AR_x \geq \frac{T_x}{BW} \quad \forall x \in CN
\end{equation}
Constraint~\eqref{eq:AggregationRouterPorts} gives the number of aggregation router ports at each IP/WDM node.

\begin{equation}
\label{eq:CoreCap1}
\begin{aligned}
&\sum_{s \in SN} \sum_{\substack{d \in PN \\ s \neq d}} T^{s,d}_{x,y} \leq W_{x,y} \cdot BW \\
&\forall x \in CN,\ y \in (CN \cap N_x)
\end{aligned}
\end{equation}
\begin{equation}
\label{eq:CoreCap2}
\begin{aligned}
&W_{x,y} \leq NW \cdot F_{x,y} \\
&\forall x \in CN,\ y \in (CN \cap N_x)
\end{aligned}
\end{equation}
Constraint~\eqref{eq:CoreCap1} ensures that the traffic on each IP/WDM link does not exceed the capacity of its activated wavelengths, and constraint~\eqref{eq:CoreCap2} ensures that the number of activated wavelengths does not exceed the fibre capacity.

\begin{equation}
\label{eq:ArrivalRate1}
\sum_{s \in SN} \sum_{\substack{d \in PN \\ s \neq d}} \sum_{y \in N_x} T^{s,d}_{y,x} = \lambda_x \quad \forall x \in N
\end{equation}
\begin{equation}
\label{eq:ArrivalRate2}
\sum_{\nu \in ARR} I_{x,\nu} \, \nu = \lambda_x \quad \forall x \in N
\end{equation}
\begin{equation}
\label{eq:ArrivalRate3}
\sum_{\nu \in ARR} I_{x,\nu} \le 1 \quad \forall x \in N
\end{equation}
Constraint~\eqref{eq:ArrivalRate1} calculates the arrival rate at node $x \in N$ as its total incoming traffic. Constraints~\eqref{eq:ArrivalRate2}--\eqref{eq:ArrivalRate3} match this rate to one arrival-rate class $\nu \in ARR$, where $I_{x,\nu}=1$ for the selected class. A node that carries no traffic selects no class.

\begin{equation}
\label{eq:QueueLookup}
\tau_x = \sum_{\nu \in ARR} I_{x,\nu}\, H_{\nu,\psi_x} \quad \forall x \in N
\end{equation}
Constraint~\eqref{eq:QueueLookup} reads the queueing delay of node $x$ from the lookup table $H_{\nu,\psi_x}$, using its selected arrival-rate class $\nu$ and its service-rate class $\psi_x \in SRR$. The class $\psi_x$ is fixed for each node and is set by its interface rate.

\begin{align}
& T^{s,d}_{x,y} \ge Z^{s,d}_{x,y} \label{eq:ZTrafficLink1} \\
& T^{s,d}_{x,y} \le C_{x,y}\, Z^{s,d}_{x,y} \label{eq:ZTrafficLink2} \\
& \forall s \in SN,\ d \in PN,\ x \in N,\ y \in N_x \nonumber
\end{align}
Constraints~\eqref{eq:ZTrafficLink1} and~\eqref{eq:ZTrafficLink2} set the route indicator $Z^{s,d}_{x,y}=1$ if flow $(s,d)$ uses link $(x,y)$, and $Z^{s,d}_{x,y}=0$ otherwise.

For each flow $(s,d)$, the queueing delay at node $y$ is counted only if the flow uses link $(x,y)$. This can be written in the non-linear form:
\begin{align}
& \tau^{s,d}_{x,y} = \tau_y \, Z^{s,d}_{x,y} \label{eq:QueueNonlinear} \\
& \forall s \in SN,\ d \in PN,\ x \in N,\ y \in N_x \nonumber
\end{align}
Since \eqref{eq:QueueNonlinear} contains the product of a continuous variable and a binary variable, the standard big-$M$ linearisation is used:
\begin{align}
\tau^{s,d}_{x,y} &\le K\, Z^{s,d}_{x,y} \label{eq:QueueLin1} \\
\tau^{s,d}_{x,y} &\le \tau_y \label{eq:QueueLin2} \\
\tau^{s,d}_{x,y} &\ge \tau_y - K\bigl(1-Z^{s,d}_{x,y}\bigr) \label{eq:QueueLin3} \\
\tau^{s,d}_{x,y} &\ge 0 \label{eq:QueueLin4} \\
& \forall s \in SN,\ d \in PN,\ x \in N,\ y \in N_x \nonumber
\end{align}
Here, $K$ is a sufficiently large constant, such that $\tau^{s,d}_{x,y}=0$ when $Z^{s,d}_{x,y}=0$ and $\tau^{s,d}_{x,y}=\tau_y$ when $Z^{s,d}_{x,y}=1$. The latency of each flow and the total latency then follow from \eqref{eq:TotalQL} and \eqref{eq:FlowQL}.

% ===================================================================
% Section IV: Reinforcement Learning Framework
% ===================================================================

\section{Reinforcement Learning Framework for Task Offloading}
\label{sec:rl}

\begin{figure}[!t]
\centering
\begin{tikzpicture}[x=1mm, y=1mm, font=\footnotesize, >=Stealth,
  box/.style={draw, rounded corners=2pt, align=center, minimum height=8mm, inner sep=2pt, fill=white},
  arr/.style={->, semithick},
  lab/.style={font=\scriptsize}]
% environment
\node[box, fill=gray!12, minimum width=70mm, minimum height=10mm] (env) at (44,0) {\textbf{Environment}\\IoT-fog-cloud network};
% agent frame and title
\draw[dashed, rounded corners=3pt] (7,-11) rectangle (82,-70);
\node[font=\footnotesize\bfseries] at (44,-15) {Agent (QL-TO or DQL-TO)};
% agent blocks
\node[box, text width=27mm] (obs) at (24,-24) {Observe state $\mathbf{s}_t$};
\node[box, text width=29mm] (upd) at (64,-24) {Update policy\\(Q-table or network)};
\node[draw, diamond, aspect=2.6, align=center, inner sep=0.5pt, fill=white] (dec) at (24,-36) {Explore or\\exploit?};
\node[box, text width=27mm] (exr) at (22,-51) {Explore: random\\action in $\mathcal{A}_t$};
\node[box, text width=33mm] (exp) at (62,-51) {Exploit: best action\\$\arg\max_{a\in\mathcal{A}_t} Q(\mathbf{s}_t,a)$};
\node[box, fill=gray!5, text width=25mm] (act) at (42,-63) {Action $a_t$\\(offloading tier)};
% arrows
\draw[arr] (19,-5) -- node[pos=0.3, left, lab]{state $\mathbf{s}_t$} (19,-20);
\draw[arr] (69,-5) -- node[pos=0.3, right, lab]{reward $r_t$} (69,-20);
\draw[arr] (obs) -- (dec);
\draw[semithick] (dec.south) -- (24,-42.5);
\draw[arr] (24,-42.5) -| node[pos=0.25, below, lab]{$\varepsilon$} (14,-47);
\draw[arr] (24,-42.5) -| node[pos=0.25, above, lab]{$1-\varepsilon$} (52,-47);
\draw[arr] (62,-28) -- node[right, lab]{Q-values} (62,-47);
\draw[arr] (exr.south) |- (act.west);
\draw[arr] (exp.south) |- (act.east);
\draw[arr] (act.south) -- (42,-74) -- node[below, lab]{action $a_t$} (3,-74) -- (3,0) -- (env.west);
\end{tikzpicture}
\caption{RL framework for IoT task offloading.}
\label{fig:RL_Model}
\end{figure}
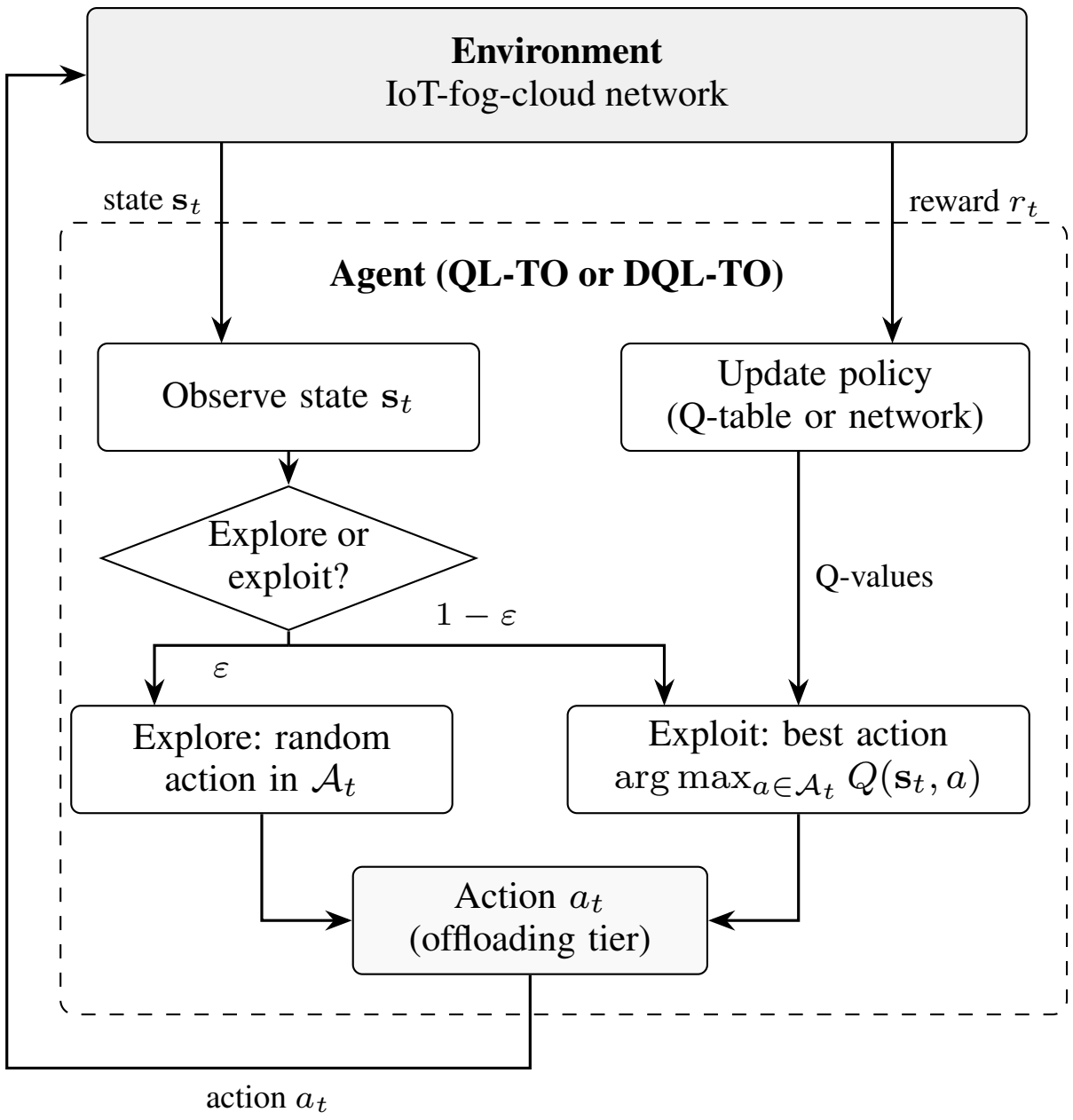

This section develops two model-free RL agents, QL-TO and DQL-TO, which learn task-offloading policies by interacting with the network, without solving the MILP at each decision interval. Fig.~\ref{fig:RL_Model} illustrates the RL framework.

\subsection{RL Framework}

The task-offloading decision is formulated as a Markov Decision Process (MDP). An MDP is defined by a state space $\mathcal{S}$, an action space $\mathcal{A}$, a transition function $\mathcal{P}$, and a reward function $\mathcal{R}$~\cite{SuttonBarto2018}. At each step $t$, the agent observes the state $\mathbf{s}_t \in \mathcal{S}$, selects an action $a_t \in \mathcal{A}$, receives a reward $r_t$, and moves to the next state $\mathbf{s}_{t+1}$. The agent follows a policy $\pi$ that maps states to actions. Its goal is to find the optimal policy $\pi^*$ that maximises the expected discounted return:
\begin{equation}
\label{eq:return}
G_t = \sum_{j=0}^{|SN|-t} \xi^{j}\, r_{t+j},
\end{equation}
where $\xi \in [0,1]$ is the discount factor and $|SN|$ is the number of steps in the episode. The quality of taking action $a$ in state $\mathbf{s}$ under policy $\pi$ is measured by the action-value function:
\begin{equation}
\label{eq:Qfunction}
Q^{\pi}(\mathbf{s},a) = \mathbb{E}_{\pi}\bigl[\, G_t \mid \mathbf{s}_t = \mathbf{s},\ a_t = a \,\bigr],
\end{equation}
where $\mathbb{E}_{\pi}[\cdot]$ denotes the expected value under policy $\pi$. The transition probabilities $\mathcal{P}(\mathbf{s}_{t+1} \mid \mathbf{s}_t, a_t)$ are not known in advance. Model-free RL methods therefore estimate the optimal action-value function $Q^{*}(\mathbf{s},a) = \max_{\pi} Q^{\pi}(\mathbf{s},a)$ directly from interaction with the environment~\cite{SuttonBarto2018}. The state space, action space, and reward function are defined below for the considered five-tier architecture.

\subsubsection{State Space \(\mathcal{S}\)}

With multiple IoT devices sharing a fixed-capacity infrastructure, the offloading problem becomes a sequential placement task. The agent places the tasks of the IoT devices one at a time within each episode. At step $t$, it decides where to place the current task while accounting for the capacity already consumed by previous placements. Each state $\mathbf{s}_t$ is a seven-dimensional continuous vector:
\begin{equation}
\label{eq:state}
\mathbf{s}_t = \bigl(\bar{w},\; \bar{i},\; c_0,\; c_1,\; c_2,\; c_3,\; c_4\bigr),
\end{equation}
where:
\begin{itemize}
    \item $\bar{w} = (PD - PD_{\min})/(PD_{\max} - PD_{\min}) \in [0,1]$ is the normalised workload, where $PD$ is the processing demand of each device in the episode, and $PD_{\min} = 500$~MIPS and $PD_{\max} = 10{,}500$~MIPS are the limits of the training range.
    \item $\bar{i} = i / (|SN|-1) \in [0,1]$ is the normalised index of the task currently being placed, where $i \in \{0,1,\ldots,|SN|-1\}$, and $\bar{i} = 0$ when $|SN| = 1$.
    \item $c_k \in [0,1]$, for $k \in \{0,1,2,3,4\}$, is the remaining capacity fraction at tier $k$ (IoT, ONU, OLT, MS, DC), defined as the ratio of unused capacity to total capacity at that tier.
\end{itemize}

The sequential formulation proceeds as follows. At the start of each episode, a workload is drawn at random and all tier capacities are fully available ($c_k = 1$ for all~$k$). At step~$t$, the agent observes the current state, selects a tier for task~$i = t-1$, and the environment deducts the corresponding processing demand from the chosen tier's remaining capacity. The episode terminates after all $|SN|$ devices have been placed, so each episode has $|SN|$ steps.

The capacity fractions $c_0, \ldots, c_4$ serve the same role as the server capacity constraints~\eqref{eq:ServerActivation1} and~\eqref{eq:ServerActivation2} of MILP-TO. They prevent the agent from overloading any single tier.

\subsubsection{Action Space \(\mathcal{A}\)}
At each time step \(t\), the agent selects an action \(a_t\) from a finite set:
\begin{equation}
\label{eq:action}
a_t \in \{0, 1, 2, 3, 4\},
\end{equation}
with each action corresponding to offloading the IoT task to one of five processing tiers in the network:
\begin{itemize}
    \item \(a_t = 0\): \textbf{IoT}: on-device processing.
    \item \(a_t = 1\): \textbf{ONU}: processing near the access network.
    \item \(a_t = 2\): \textbf{OLT}: processing at the access aggregation point.
    \item \(a_t = 3\): \textbf{MS}: intermediate processing in the metro layer.
    \item \(a_t = 4\): \textbf{DC}: centralised cloud processing.
\end{itemize}
The choice of action affects both power consumption (processing and transport) and end-to-end latency. At each step, an action mask restricts the agent to tiers that can actually handle the device's demand. This set of valid actions is denoted by $\mathcal{A}_t \subseteq \mathcal{A}$. The mask enforces the capacity limits.

\subsubsection{Reward Function \(\mathcal{R}\)}
\label{subsec:reward}

The reward guides the agent towards low-cost placements. It uses the same normalised cost as the trade-off objective of MILP-TO in~\eqref{eq:MultiObj}, so the agents and MILP-TO minimise the same quantity. Let $P_t$ and $L_t$ be the total power consumption and the total end-to-end latency of the tasks placed in the first $t$ steps of the episode. They are calculated with the power and latency models of MILP-TO in Section~\ref{sec:milp}, which include the network and processing power, the propagation delay and the M/M/1 queueing delays along the path of each task, where the queueing delays include the transmission and processing delays. The normalised cost after $t$ placements is:
\begin{equation}
\label{eq:cost}
f_t = \alpha\,\frac{P_t}{TPC^{\text{cloud}}} + \beta\,\frac{L_t}{TL^{\text{cloud}}},
\end{equation}
where $TPC^{\text{cloud}}$ and $TL^{\text{cloud}}$ are the total power and the total latency of the cloud-only placement at the current workload, as in~\eqref{eq:MultiObj}, and $(\alpha,\beta) = (1,0)$, $(0,1)$ and $(0.5,0.5)$ under the energy, latency and trade-off objectives, respectively.

Each placement adds load to the network and therefore raises the cost. The reward of step $t$ is the negative of this rise, with a bonus at the end of the episode:
\begin{equation}
\label{eq:reward}
\begin{aligned}
r_t = {} & -10\bigl[\min(f_t, f_{\max}) - \min(f_{t-1}, f_{\max})\bigr] \\
& + 10\,\mathbf{1}\bigl[t = |SN|\bigr],
\end{aligned}
\end{equation}
where the factor 10 scales the reward, $\mathbf{1}[\cdot]$ equals 1 when its condition holds and 0 otherwise, and $f_{\max} = 2$ is a cost cap. Since no task has been placed at the start of an episode, $f_0 = 0$, and the rewards of an episode add up to the undiscounted return:
\begin{equation}
\label{eq:epreturn}
\sum_{t=1}^{|SN|} r_t = 10\bigl(1 - \min(f_{|SN|}, f_{\max})\bigr),
\end{equation}
where $f_{|SN|}$ is the cost of the whole placement. The return is at most 10, it is zero when the placement costs as much as the cloud-only placement, and it is positive only when the placement costs less. The cloud values are fixed for a given workload, so the placement with the highest return is the optimal placement of MILP-TO under each objective.

The per-step reward shows the agent how much each placement adds to the cost. With a reward only at the end of the episode, the agent could not tell which placement caused a high cost. This is known as the credit-assignment problem~\cite{SuttonBarto2018}.

The cap $f_{\max}$ is needed for tiers that are close to full. Near a full tier, the M/M/1 delay in~\eqref{eq:QueueDelay} grows very quickly, and the cost of a poor placement can be hundreds of times the cloud cost. Such values give very large negative rewards and make training unstable. With the cap, every placement that costs more than twice the cloud-only placement receives the same lowest return of $-10$. Placements that cost less than twice the cloud keep their order, so the optimal placement is not affected.

\subsection{Optimum Policy Computation}
\label{sec:policy}

\subsubsection{Q-Learning-based Task Offloading (QL-TO)}
\label{sec:qlto}

QL-TO maintains a tabular state--action value function $Q(\mathbf{s},a)$. At each step, the agent observes state~$\mathbf{s}_t$, selects action~$a_t$, receives reward~$r_t$, and transitions to~$\mathbf{s}_{t+1}$. The Q-value is then updated using the temporal-difference rule~\cite{SuttonBarto2018}:
\begin{equation}
\label{eq:QLupdate}
\begin{aligned}
Q(\mathbf{s}_t,a_t) \leftarrow {} & Q(\mathbf{s}_t,a_t) + \eta \Bigl[\, r_t \\
& + \xi \max_{a' \in \mathcal{A}_{t+1}} Q(\mathbf{s}_{t+1},a') - Q(\mathbf{s}_t,a_t) \Bigr],
\end{aligned}
\end{equation}
where $\eta$ is the learning rate, and $\mathcal{A}_{t+1}$ is the set of valid actions in the next state, so the target uses only placements that are possible. The agent selects actions using the $\varepsilon$-greedy policy over the valid action set:
\begin{equation}
\label{eq:egreedy}
a_t =
\begin{cases}
\text{a random action in } \mathcal{A}_t & \text{with probability } \varepsilon, \\
\arg\max_{a \in \mathcal{A}_t} Q(\mathbf{s}_t,a) & \text{otherwise}.
\end{cases}
\end{equation}
The exploration rate $\varepsilon$ starts at $\varepsilon_{\max}$ and decays exponentially, once per episode, until it reaches $\varepsilon_{\min}$ after 80\% of the training episodes. It then stays at $\varepsilon_{\min}$, so the last 20\% of training refines the learned policy with little random exploration. Since the state vector is continuous, QL-TO discretises each state element into a small number of bins to build finite Q-table keys, as listed in Table~\ref{tab:RL_parameters}.

\subsubsection{Deep Q-Learning-based Task Offloading (DQL-TO)}
\label{sec:dqlto}

DQL-TO replaces the Q-table with a neural network $Q(\mathbf{s},a;\theta)$ with parameters $\theta$. The network takes the seven-element state vector $\mathbf{s}_t$ as input and outputs one Q-value for each of the $|\mathcal{A}| = 5$ offloading tiers, through three hidden layers of 256, 256 and 128 neurons with rectified linear unit (ReLU) activations~\cite{goodfellow2016deep}. Unlike the Q-table, the network can generalise to states not seen in training. Actions are selected with the same $\varepsilon$-greedy rule in~\eqref{eq:egreedy} and the same action mask.

DQL-TO follows the standard deep Q-network framework~\cite{mnih2015human}. Each transition $(\mathbf{s}_t, a_t, r_t, \mathbf{s}_{t+1})$ is stored in an experience replay buffer, and a mini-batch of $B$ transitions is sampled at random from it at each training step. Random sampling breaks the correlation between consecutive transitions and makes training more stable. A separate target network $Q'(\mathbf{s},a;\theta')$ calculates the learning targets, and its parameters $\theta'$ are copied from the main network at a fixed interval. For each sampled transition $b$, the target value is:
\begin{equation}
\label{eq:DQNtarget}
Y_b = r_b + \xi \max_{a' \in \mathcal{A}'_{b}} Q'(\mathbf{s}'_{b},a';\theta'),
\end{equation}
where $\mathbf{s}'_{b}$ is the next state of transition $b$, $\mathcal{A}'_{b}$ is the set of valid actions in it, and the second term is zero when $\mathbf{s}'_{b}$ is terminal, that is, after the last task of the episode has been placed. The main network is trained to minimise the mean squared error between the target values and its own predictions:
\begin{equation}
\label{eq:DQNloss}
J(\theta) = \frac{1}{B} \sum_{b=1}^{B} \bigl( Y_b - Q(\mathbf{s}_b, a_b;\theta) \bigr)^2 .
\end{equation}
All hyperparameters, including the learning rate, the optimiser, the replay buffer size, the mini-batch size and the target-network update interval, are listed in Table~\ref{tab:RL_parameters}.

\section{Performance Evaluation}
\label{sec:results}

This section first describes the simulation setup and the convergence of the two agents. It then compares MILP-TO, QL-TO, DQL-TO and the cloud-only baseline under the energy objective, the latency objective and the energy--latency trade-off objective. Finally, it compares the three objectives directly.

\subsection{Simulation Setup}
\label{sec:setup}

\subsubsection{Evaluation Scenarios}
The evaluation compares MILP-TO, QL-TO and DQL-TO with a cloud-only baseline, in which every task is routed to the data centre without optimisation. MILP-TO gives the optimal placement but is not practical for online use, as discussed in Section~\ref{sec:intro}. QL-TO and DQL-TO are practical but suboptimal, so any gap between them and MILP-TO reflects this difference.

MILP-TO is implemented in Python with the PuLP~2.9 library~\cite{mitchell2011pulp} and solved to optimality with the CBC~2.10 solver~\cite{forrest2019cbc}. Since each tier is reached by a single path and $U = 1$, the route of a task is fixed by its placement, and the model reduces exactly to choosing a tier for each task. All devices have the same demand, so the processing latency at a tier depends only on the number of tasks placed there. For the network nodes, the arrival rate is taken as the total traffic of all devices, an upper bound that does not depend on the placement. The same latency values are used for all methods, so they are compared on the same basis.

QL-TO and DQL-TO are implemented in Python, and DQL-TO uses the PyTorch library. Each agent is trained for 50{,}000 episodes in each scenario and under each objective, with five random seeds. At the start of each training episode, the workload of the devices is drawn at random from a uniform distribution between 500 and 10{,}500~MIPS, and the cloud-only power and latency in~\eqref{eq:cost} are calculated for that workload. After training, each agent is tested with its greedy policy ($\varepsilon = 0$) at ten workloads, from 1{,}000 to 10{,}000~MIPS. These exact values are not fixed training points, so the agents must generalise across the range.

The cloud-only placement is always available, and its cost can be calculated in advance from the workload. A simple check is therefore added at test time: if the placement chosen by an agent costs more than the cloud-only placement, all tasks are sent to the cloud. The cost is the power, the latency or $f_{|SN|}$ in~\eqref{eq:cost} under the energy, latency and trade-off objectives, respectively.

The figures show one seed at each workload: the seed whose cost is the median of the five. In this way, the power and the latency shown at a workload come from the same trained agent.

Three scenarios are considered to evaluate scalability. Scenario~1 uses a single IoT device ($|SN| = 1$). Scenario~2 uses five devices ($|SN| = 5$) connected to one ONU. Scenario~3 uses ten devices ($|SN| = 10$) connected to two ONUs.

\subsubsection{Workload Intensity}
Each source node $s \in SN$ generates an uplink video or sensing stream with traffic rate $BD_s$ (Mb/s) that must be transported and processed. To cover representative surveillance-style operating points, $BD_s \in [1,10]$~Mb/s is considered. This range spans the bitrates recommended for common camera resolutions and frame rates, from about 1~Mb/s for a 720p stream at 8 frames per second to about 10~Mb/s for a 1080p stream at 30 frames per second~\cite{hikvision_bitrate_guide}. The processing demand is assumed to scale linearly with the input data, so that $PD_s = \kappa\, BD_s$, where $\kappa$ is the processing intensity in MIPS per Mb/s. A representative computation intensity reported for mobile edge computing is $\chi = 737.5$ CPU cycles per bit~\cite{irshad2021wireless}. Assuming one instruction per CPU cycle, and since both MIPS and Mb/s are scaled by $10^6$, this gives $\kappa = 737.5$~MIPS per Mb/s. To remain conservative, $\kappa$ is set to 1{,}000~MIPS per Mb/s in the evaluations.

\subsubsection{Power and Device Parameters}
The fraction $\phi$ of the idle power allocated to the application is set to $0.03$ for shared networking equipment, such as metro and core equipment and high-capacity aggregation devices. Sharing the idle power of common equipment in proportion to the traffic of the application follows~\cite{MdIsa2020Healthcare,yosuf2020energy}. The value of 0.03 is an assumption, based on the forecast that video surveillance accounts for about 3\% of global Internet video traffic~\cite{cisco_vni_2022}. The WiFi interface of an IoT device is dedicated to the considered application, so its full idle power is attributed to the application ($\phi = 1$)~\cite{yosuf2020energy}. The same holds for the ONUs, which serve only the considered IoT devices, so no $\phi$ is applied to their idle power in~\eqref{eq:AccessPower}.

IoT devices and ONUs do not operate inside a dedicated cooled facility, so their PUE is set to 1~\cite{GreenGridPUE2012}. For network nodes hosted in telecom sites, energy-efficiency studies commonly use a PUE of about 1.5~\cite{lawey2014distributed}, while efficient hyperscale data centres can achieve about 1.1~\cite{Google2025Environmental}. A PUE of 1.4 is reported for best-practice metro fog sites~\cite{Alharbi2020VMPlacement}. Accordingly, the PUE is set to 1.5 for the OLT and core nodes, 1.4 for the metro nodes, and 1.12 for the data centre.

For networking equipment, the interface rates reflect current commercial deployments at each tier (Table~\ref{table:device_specifications}). The access bit rate is set to 10~Gb/s to reflect XGS-PON line rates~\cite{ituG9807}, and metro and core interfaces are modelled using 400~Gb/s-class Ethernet rates~\cite{ieee8023bs}. Power values are taken from published energy-efficiency studies. When an idle value is not reported, the idle power is set to $P_{\text{idle}} = 0.9\,P_{\max}$, following measurement studies showing that backbone and aggregation equipment consumes most of its maximum power even at low utilisation~\cite{chabarek2008power,mahadevan2009power}. The energy per bit is calculated as $E_b=(P_{\max}-P_{\text{idle}})/\text{BR}$, which matches the linear power profile in~\eqref{eq:linear_power}. The IP/WDM core values follow~\cite{elmirghani2018greentouch,yosuf2020energy}: each fibre carries $NW = 32$ wavelengths at $BW = 40$~Gb/s, and EDFAs are placed every 80~km. The core link to the data centre is 300~km long, the same distance used for its propagation delay below, which gives five EDFAs. The metro router redundancy factor is $RF = 2$~\cite{yosuf2020energy}. For the propagation delay, the distances from an IoT device to its ONU, from the ONU to the OLT, from the OLT to the metro node and from the metro node to the data centre are set to 0.1, 10, 5 and 300~km, respectively~\cite{alahmadi2020energy}.

\begin{table}[!t]
\centering
\caption{Power and Bit Rate Specifications of Networking Devices.}
\label{table:device_specifications}
\resizebox{\columnwidth}{!}{%
\begin{tabular}{|l|c|c|c|c|}
\hline
\textbf{Device} & \textbf{P\textsubscript{max} (W)} &
\textbf{P\textsubscript{idle} (W)} & \textbf{BR (Gb/s)} &
\textbf{E\textsubscript{b} (W/Gb/s)} \\ \hline
IoT WiFi (802.11n)
  & 0.56~\cite{yosuf2020energy}
  & 0.34~\cite{yosuf2020energy}
  & 0.1 & 2.2 \\ \hline
ONU (XGS-PON CPE)
  & 6.0~\cite{baliga2010green}
  & 5.4~\cite{baliga2010green}
  & 10~\cite{ituG9807} & 0.06 \\ \hline
OLT (access aggregation)
  & 265~\cite{lawey2014distributed}
  & 239~\cite{chabarek2008power}
  & 40~\cite{ieee_8023ba} & 0.65 \\ \hline
Metro Switch
  & 253~\cite{lawey2014distributed}
  & 228~\cite{chabarek2008power}
  & 400~\cite{ieee8023bs} & 0.06 \\ \hline
Metro Router
  & 265~\cite{lawey2014distributed}
  & 239~\cite{chabarek2008power}
  & 400~\cite{ieee8023bs} & 0.07 \\ \hline
Core IP Router
  & 265~\cite{lawey2014distributed}
  & 239~\cite{chabarek2008power}
  & 400~\cite{ieee8023bs} & 0.07 \\ \hline
Transponder
  & 129~\cite{elmirghani2018greentouch}
  & 116~\cite{yosuf2020energy}
  & 40~\cite{elmirghani2018greentouch} & 0.32 \\ \hline
EDFA
  & 11.8~\cite{yosuf2020energy}
  & 11~\cite{elmirghani2018greentouch}
  & 40~\cite{elmirghani2018greentouch} & 0.02 \\ \hline
Optical Switch
  & 85~\cite{elmirghani2018greentouch}
  & 77~\cite{yosuf2020energy}
  & 40~\cite{elmirghani2018greentouch} & 0.2 \\ \hline
Regenerator
  & 71.4~\cite{elmirghani2018greentouch}
  & 64~\cite{yosuf2020energy}
  & 40~\cite{elmirghani2018greentouch} & 0.19 \\ \hline
\end{tabular}%
}
\end{table}

For processing nodes, representative compute platforms are used at each tier (Table~\ref{tab:processing_devices}). The IoT and ONU processing power values are taken from the Raspberry Pi Zero~2~W~\cite{raspberrypi_zero2w} and Raspberry Pi~5~\cite{raspberrypi5docs} datasheets, respectively. The processing capacity is calculated as $CAP_d = \mathit{CLK} \times \text{IPC} \times n_{\text{cores}} \times 10^3$ (in MIPS, with $\mathit{CLK}$ in GHz), using 16, 4, 2, 2 and 1 cores at the DC, MS, OLT, ONU and IoT tiers, respectively. The energy per instruction is calculated as $EPI_d = (P_{\text{act}}-P_{\text{idle}})/CAP_d$ and reported in $\mu$W/MIPS.

\begin{table}[!t]
\centering
\caption{Processing Nodes' Specifications.}
\label{tab:processing_devices}
\scriptsize
\setlength{\tabcolsep}{2.5pt}
\begin{tabular}{|c|l|c|c|c|c|c|c|}
\hline
\textbf{Tier} & \textbf{Node model} &
\textbf{\begin{tabular}[c]{@{}c@{}}P\textsubscript{act}\\ {[}W{]}\end{tabular}} &
\textbf{\begin{tabular}[c]{@{}c@{}}P\textsubscript{idle}\\ {[}W{]}\end{tabular}} &
\textbf{\begin{tabular}[c]{@{}c@{}}Clk\\ {[}GHz{]}\end{tabular}} &
\textbf{\begin{tabular}[c]{@{}c@{}}CAP\textsubscript{d}\\ {[}MIPS{]}\end{tabular}} &
\textbf{\begin{tabular}[c]{@{}c@{}}EPI\\ {[}$\mu$W/MIPS{]}\end{tabular}} &
\textbf{IPC} \\
\hline
DC  & Xeon Gold 6326 & 185~\cite{intel_xeon_gold_6326} & 110~\cite{specpower2008} & 2.9~\cite{intel_xeon_gold_6326} & 185{,}600 & 404 & 4 \\ \hline
MS  & Xeon D-1718T & 46~\cite{intel_xeon_d1718t} & 28~\cite{specpower2008} & 2.4 & 38{,}400 & 469 & 4 \\ \hline
OLT & Xeon D-1702 & 25~\cite{intel_xeon_d1702} & 15~\cite{specpower2008} & 1.7~\cite{intel_xeon_d1702} & 10{,}200 & 980 & 3 \\ \hline
ONU & RPi 5 Model B & 12~\cite{raspberrypi5docs} & 3~\cite{raspberrypi5docs} & 2.4~\cite{raspberrypi5docs} & 9{,}600 & 938 & 2 \\ \hline
IoT & RPi Zero 2 W & 3~\cite{raspberrypi_zero2w} & 0.7~\cite{raspberrypi_zero2w} & 1.0~\cite{raspberrypi_zero2w} & 1{,}000 & 2{,}300 & 1 \\ \hline
\end{tabular}
\end{table}

\subsubsection{RL Hyperparameters}
Table~\ref{tab:RL_parameters} lists the hyperparameters of QL-TO and DQL-TO. The same values are used for all objectives and all scenarios.

\begin{table}[!t]
\centering
\caption{Key RL Hyperparameters for QL-TO and DQL-TO.}
\label{tab:RL_parameters}
\resizebox{\columnwidth}{!}{%
\begin{tabular}{|l|c|c|}
\hline
\textbf{Parameter} & \textbf{QL-TO} & \textbf{DQL-TO} \\ \hline
Learning rate & 0.1 & $5 \times 10^{-4}$ \\ \hline
Discount factor & 0.99 & 0.99 \\ \hline
Initial exploration $\varepsilon_{\max}$ & 1.0 & 1.0 \\ \hline
Minimum exploration $\varepsilon_{\min}$ & 0.01 & 0.01 \\ \hline
$\varepsilon$ decay & Exponential, per episode & Exponential, per episode \\ \hline
Training episodes & 50{,}000 & 50{,}000 \\ \hline
Replay buffer size & -- & 10{,}000 \\ \hline
Mini-batch size & -- & 64 \\ \hline
Target network update & -- & Every 100 steps \\ \hline
Hidden layers & -- & 256, 256, 128 (ReLU) \\ \hline
Optimiser & -- & Adam \\ \hline
Action masking & Yes & Yes \\ \hline
State discretisation & \makecell{3 bins per $c_k$, 11 for $\bar{w}$,\\ one per task for $\bar{i}$} & -- (continuous) \\ \hline
\end{tabular}%
}
\end{table}

\subsection{Convergence of QL-TO and DQL-TO}
\label{sec:convergence}

\begin{figure*}[!t]
\centering
\subfloat[Energy objective]{\includegraphics[width=0.32\textwidth]{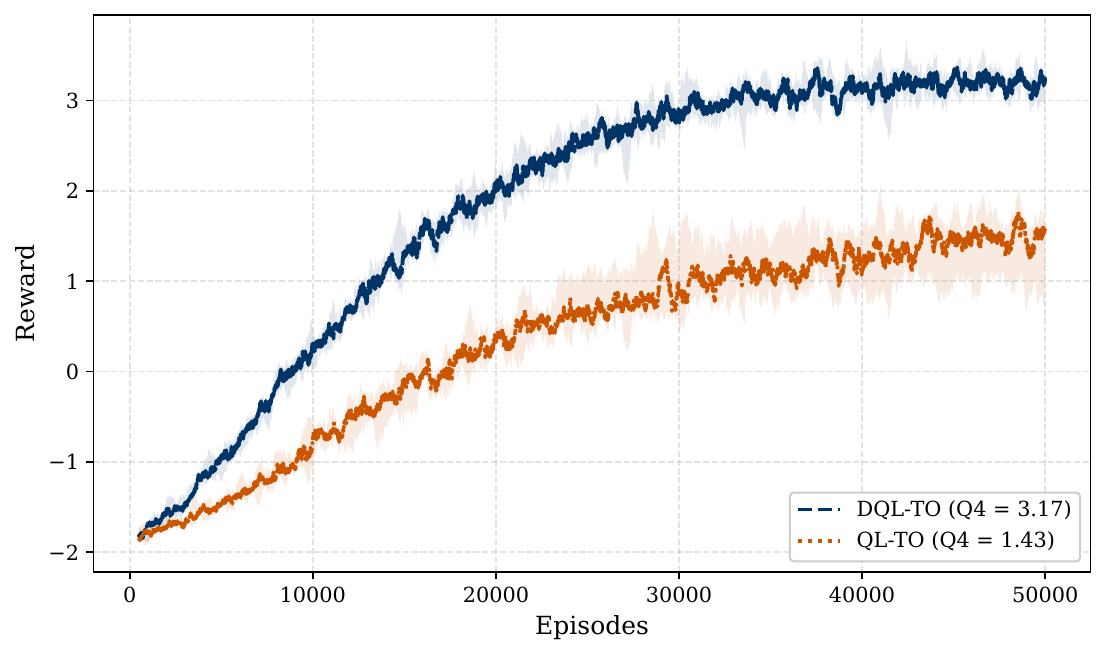}%
\label{fig:lc_energy}}
\hfil
\subfloat[Latency objective]{\includegraphics[width=0.32\textwidth]{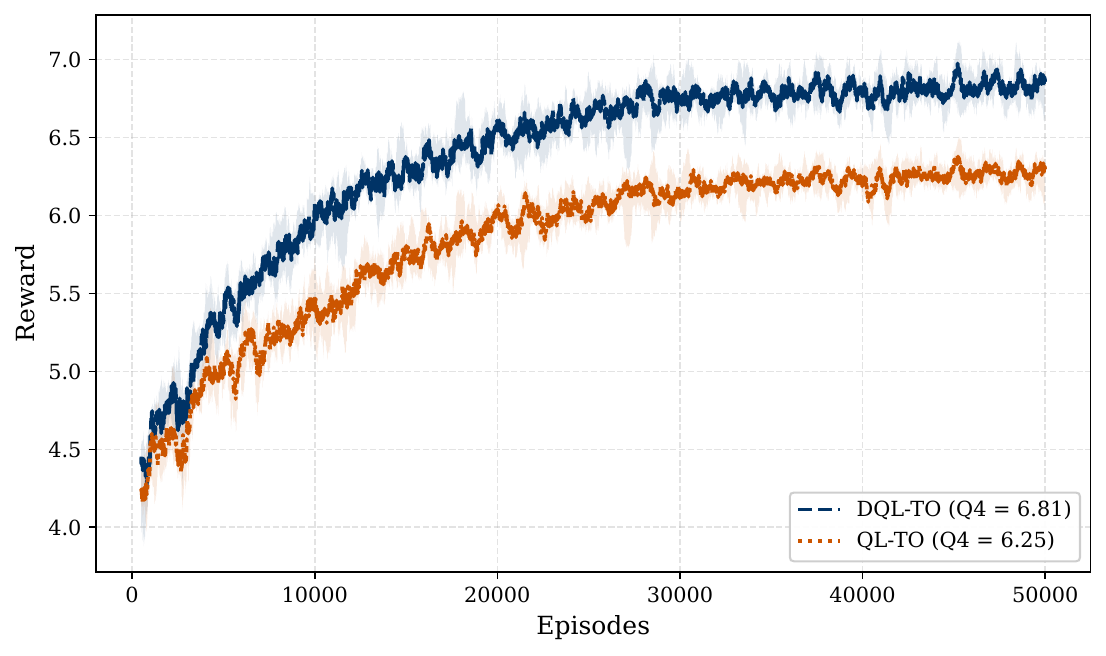}%
\label{fig:lc_latency}}
\hfil
\subfloat[Trade-off objective]{\includegraphics[width=0.32\textwidth]{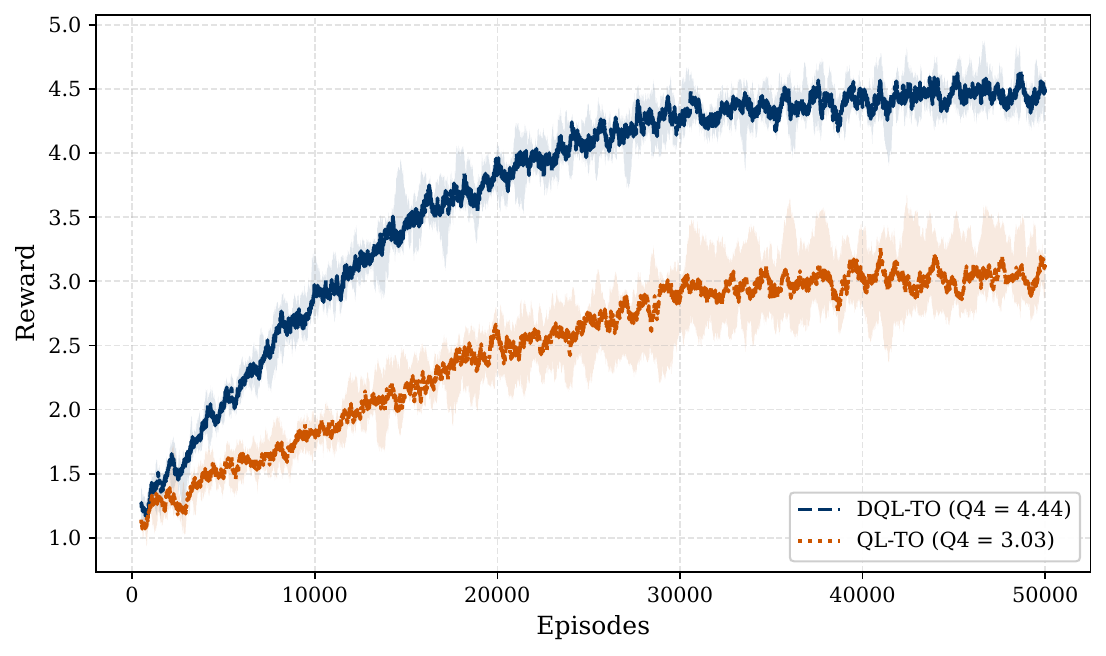}%
\label{fig:lc_trade}}
\caption{Learning curves of QL-TO and DQL-TO with 10 IoT devices under the three objectives.}
\label{fig:learning_curves}
\end{figure*}

Fig.~\ref{fig:learning_curves} shows the learning curves of QL-TO and DQL-TO under the three objectives with ten IoT devices, the largest scenario. The workload of each episode is drawn at random between 500 and 10{,}500~MIPS, so each curve covers the whole workload range, and by~\eqref{eq:epreturn} the return of an episode is at most 10. Each curve is the median of the five seeds after a 500-episode moving average, and the shaded band shows the range across the seeds. The mean return over the final 12{,}500 episodes is referred to as the Q4 reward.

Under the energy objective (Fig.~\ref{fig:learning_curves}(a)), the Q4 reward is 3.17 for DQL-TO and 1.43 for QL-TO. The value of DQL-TO is close to the mean return of the optimal MILP-TO placements at the ten test workloads, which is about 3.3. These returns are low, because from 7{,}000~MIPS the fog tiers are almost full and even the optimal placement saves no power, so its return is zero. The five seeds of DQL-TO end within 0.05 of each other, while those of QL-TO range from 0.96 to 1.56. QL-TO is weaker because its Q-table groups the states into bins. Each workload bin covers about 1{,}000~MIPS, and each capacity fraction has only three bins, so states that need different placements share the same Q-values. DQL-TO uses the exact workload and remaining capacities, so it can tell these states apart.

Under the latency objective (Fig.~\ref{fig:learning_curves}(b)), the Q4 reward is 6.81 for DQL-TO and 6.25 for QL-TO, and the mean optimal return is about 6.9. The rewards are higher than under the energy objective, because fog placements reduce the latency at all workloads, even when the fog tiers are almost full. The gap between the agents is smaller, because a placement that is not optimal still gives a large latency saving over the cloud.

Under the trade-off objective (Fig.~\ref{fig:learning_curves}(c)), the Q4 reward is 4.44 for DQL-TO and 3.03 for QL-TO, and the mean optimal return is about 4.6. The gap between the agents is larger than under the latency objective, because the trade-off cost includes the power, as under the energy objective.

\subsection{Energy-Efficient Objective}
\label{sec:energy}

\begin{figure*}[!t]
\centering
\subfloat[1 IoT device]{\includegraphics[width=0.32\textwidth]{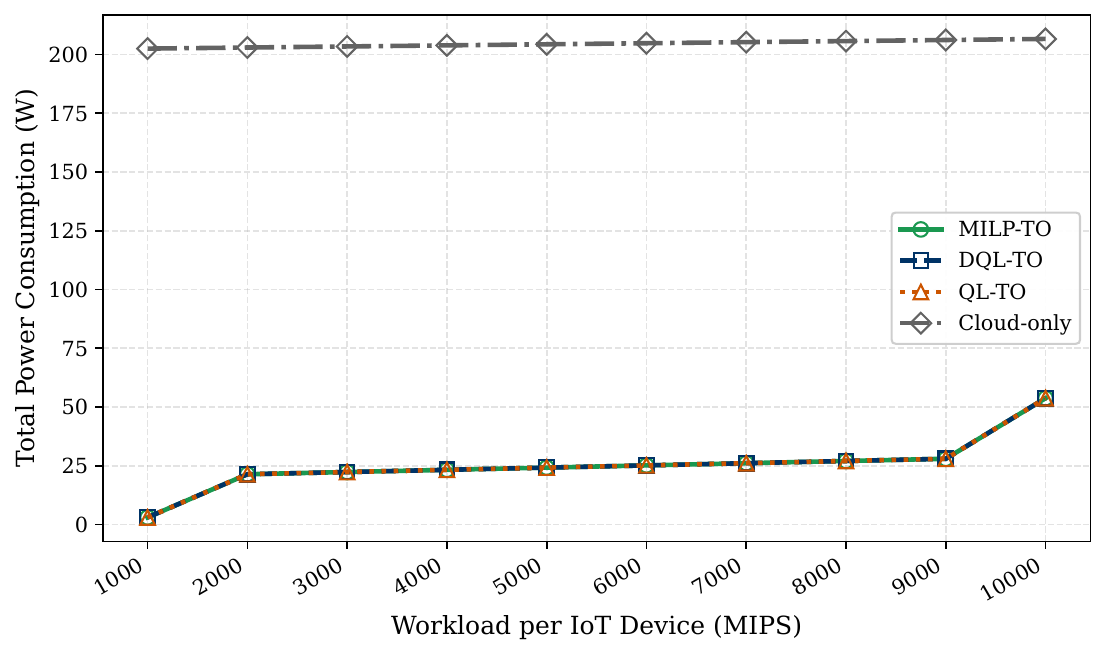}%
\label{fig:power_1iot_energy}}
\hfil
\subfloat[5 IoT devices]{\includegraphics[width=0.32\textwidth]{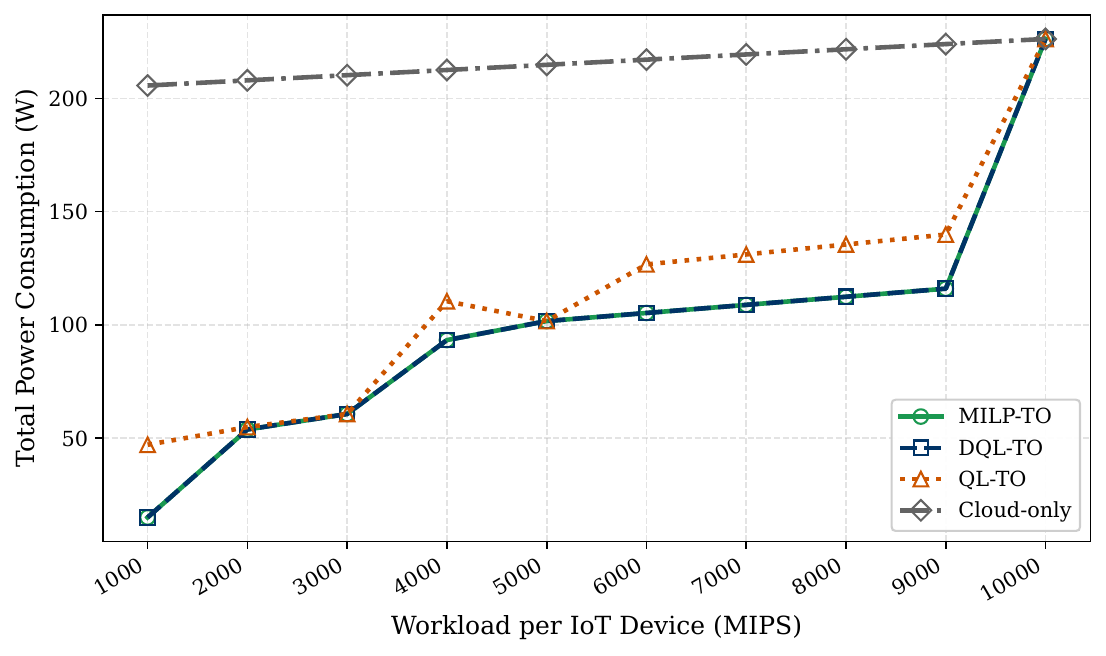}%
\label{fig:power_5iot_energy}}
\hfil
\subfloat[10 IoT devices]{\includegraphics[width=0.32\textwidth]{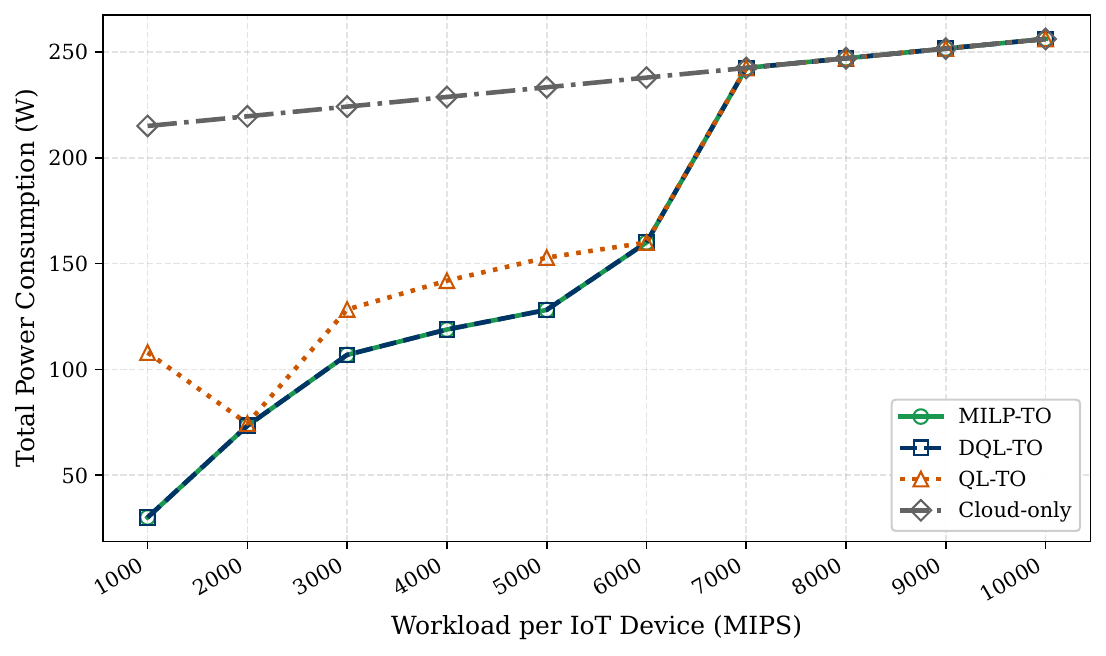}%
\label{fig:power_10iot_energy}}
\caption{Total power consumption under the energy objective.}
\label{fig:power_energy}
\end{figure*}

This subsection evaluates the energy objective, which minimises the total power consumption across all networking and processing equipment.

Fig.~\ref{fig:power_energy}(a) shows the total power consumption for a single IoT device. Both agents match MILP-TO at all ten workloads. At 1{,}000~MIPS, all three methods process the task at the IoT device, which consumes 3.0~W, 98.5\% less than the cloud-only placement (202.5~W). From 2{,}000 to 9{,}000~MIPS, the task is placed at the ONU, because it is larger than the 1{,}000~MIPS capacity of the IoT device. At 10{,}000~MIPS, the task is larger than the ONU capacity of 9{,}600~MIPS, so it is placed at the OLT (53.7~W, 74.0\% below the cloud).

Fig.~\ref{fig:power_energy}(b) shows the results for five IoT devices. The capacity limits now shape the placement. At 1{,}000~MIPS, MILP-TO processes all tasks at the IoT devices. At 2{,}000~MIPS, the total demand is 10{,}000~MIPS, and MILP-TO places four tasks at the ONU and one at the OLT (53.8~W, 74.1\% below the cloud). From 4{,}000~MIPS, it uses the MS for most tasks, for example one task at the ONU and four at the MS from 5{,}000 to 9{,}000~MIPS. At 10{,}000~MIPS, each task is larger than the ONU capacity, and the fog tiers can hold only four of the five tasks. Once the data centre must be used, it is the most efficient tier, so MILP-TO sends all tasks there.

DQL-TO matches MILP-TO at all ten workloads. QL-TO matches MILP-TO at 3{,}000 and 5{,}000~MIPS and is within 2\% at 2{,}000~MIPS. At 4{,}000~MIPS and from 6{,}000 to 9{,}000~MIPS, it uses 18--21\% more power, because it places one or two tasks at the OLT, while MILP-TO places them at the MS. At 1{,}000~MIPS, it processes only one task locally and sends the others to the ONU and OLT. Its first workload bin covers 500 to 1{,}500~MIPS, and a task above 1{,}000~MIPS cannot be processed locally, so QL-TO learns little about local processing in this bin. At 10{,}000~MIPS, all its tasks are processed at the cloud, which matches MILP-TO.

Fig.~\ref{fig:power_energy}(c) shows the total power consumption for ten IoT devices. At 1{,}000~MIPS, MILP-TO processes all tasks at the IoT devices (30.0~W, 86.0\% below the cloud-only placement of 215.0~W). At 2{,}000~MIPS, it places nine tasks at the ONUs and one at the OLT (73.3~W, 66.6\% below the cloud). As the workload grows, it moves tasks to the MS: six tasks at the ONUs and four at the MS at 3{,}000~MIPS, and three at the ONUs, one at the OLT and six at the MS at 6{,}000~MIPS (160.0~W, 32.8\% below the cloud). From 7{,}000~MIPS, the total demand of 70{,}000--100{,}000~MIPS exceeds the combined fog capacity of 67{,}800~MIPS (19{,}200 at the ONUs, 10{,}200 at the OLT and 38{,}400 at the MS). The data centre must then be used, and once it is used, it is the most efficient tier, so MILP-TO sends all tasks there, as with five devices.

DQL-TO matches MILP-TO at all ten workloads. At 7{,}000 and 8{,}000~MIPS, this match comes from the cloud check: DQL-TO keeps two tasks at the ONUs, which costs up to 0.5\% more than the cloud, so the check sends all its tasks to the cloud. At 1{,}000~MIPS, QL-TO places most tasks at the ONUs instead of processing them locally, for the same reason as with five devices. It is within 2\% of MILP-TO at 2{,}000~MIPS, uses 19--20\% more power from 3{,}000 to 5{,}000~MIPS, and matches MILP-TO at 6{,}000~MIPS. From 7{,}000~MIPS, all its tasks are processed at the cloud, which matches MILP-TO.

\subsection{Low-Latency Objective}
\label{sec:latency}

\begin{figure*}[!t]
\centering
\subfloat[1 IoT device]{\includegraphics[width=0.32\textwidth]{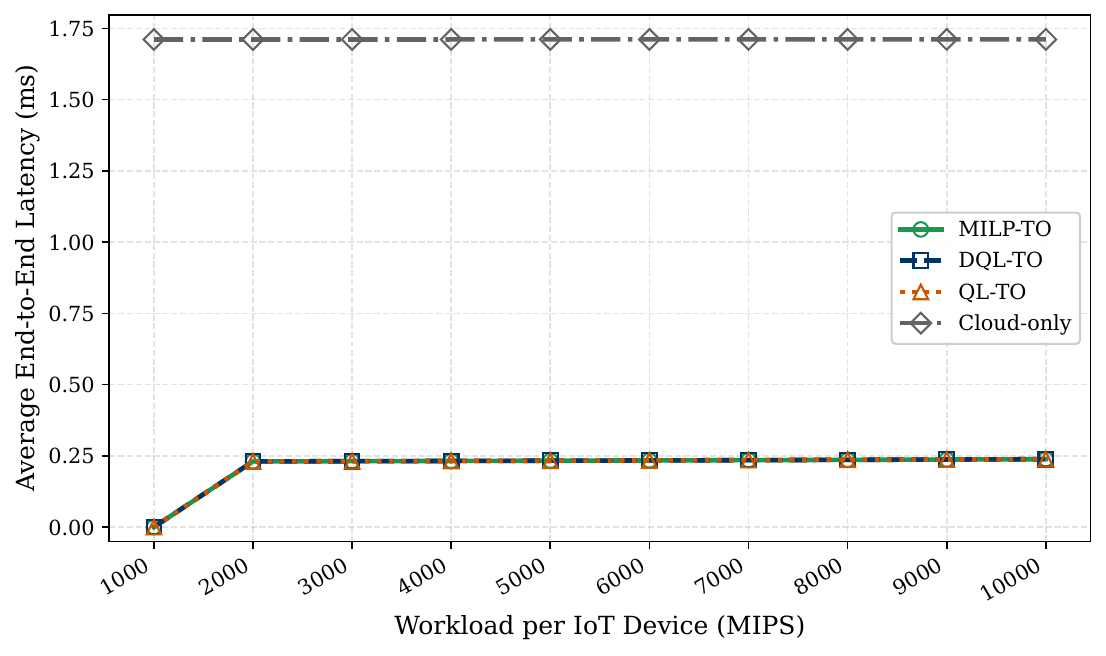}%
\label{fig:latency_1iot_latency}}
\hfil
\subfloat[5 IoT devices]{\includegraphics[width=0.32\textwidth]{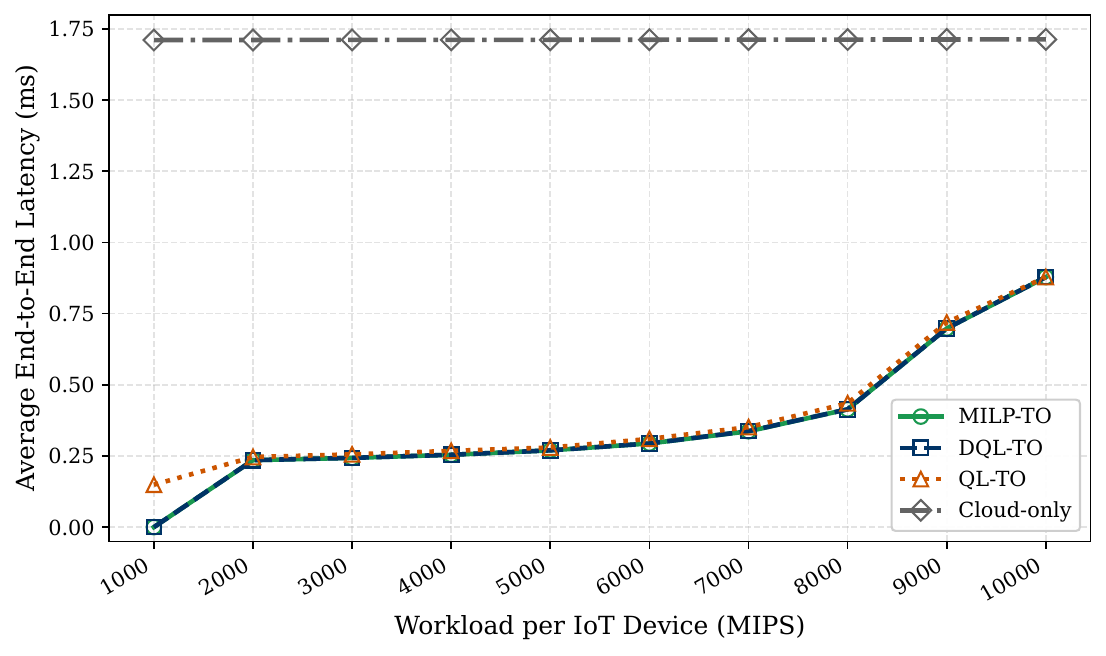}%
\label{fig:latency_5iot_latency}}
\hfil
\subfloat[10 IoT devices]{\includegraphics[width=0.32\textwidth]{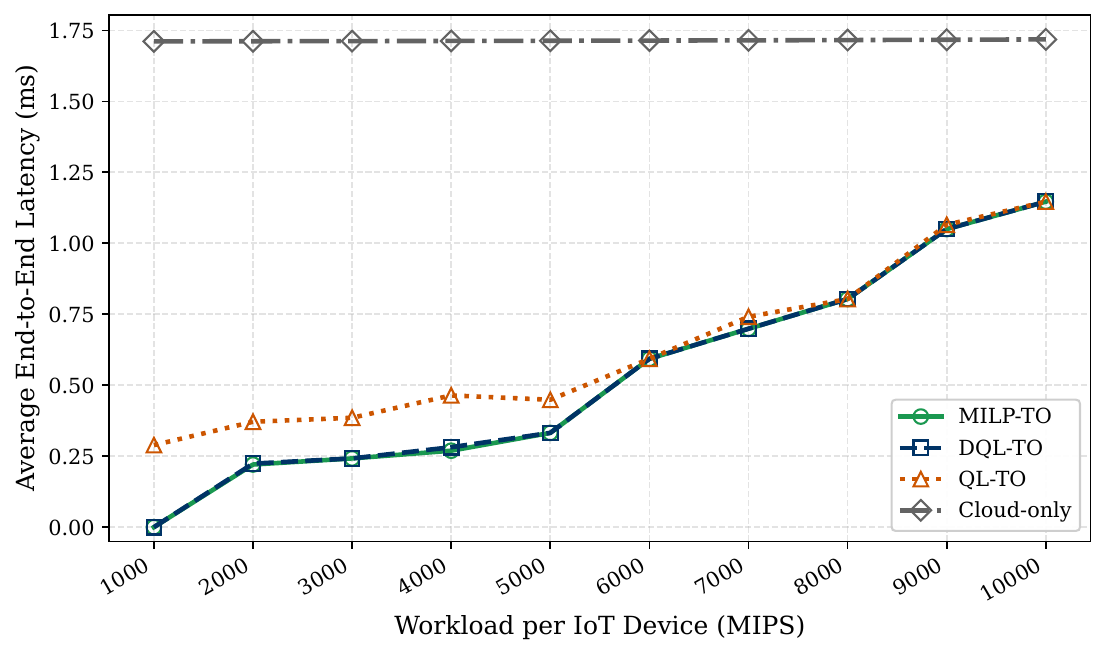}%
\label{fig:latency_10iot_latency}}
\caption{Average end-to-end latency under the latency objective.}
\label{fig:latency_latency}
\end{figure*}

This subsection evaluates the latency objective, which minimises the total end-to-end latency of all tasks.

Fig.~\ref{fig:latency_latency}(a) shows the average latency for a single IoT device. Both agents match MILP-TO at all ten workloads. At 1{,}000~MIPS, all three methods process the task at the IoT device, with zero latency. From 2{,}000 to 10{,}000~MIPS, MILP-TO places the task at the MS, with a latency of 0.23--0.24~ms, about 86\% below the cloud-only placement (1.71~ms). Although the ONU is closer to the device, the MS gives a lower latency, because its server has a larger capacity and therefore a shorter queue.

Fig.~\ref{fig:latency_latency}(b) shows the results for five IoT devices. At 1{,}000~MIPS, MILP-TO processes all tasks at the IoT devices. From 2{,}000 to 7{,}000~MIPS, it places one task at the ONU and four at the MS, with a latency of 0.24--0.34~ms. At 8{,}000 and 9{,}000~MIPS, it uses the OLT instead of the ONU. At 10{,}000~MIPS, it sends two tasks to the data centre (0.88~ms, 48.7\% below the cloud).

DQL-TO matches MILP-TO at nine of the ten workloads, and its latency is 0.2\% higher at 7{,}000~MIPS. At 1{,}000~MIPS, QL-TO does not process all tasks locally, for the same reason as under the energy objective, and its latency is 0.15~ms higher. From 2{,}000 to 9{,}000~MIPS, its latency is 0.01--0.02~ms higher, and it matches MILP-TO at 10{,}000~MIPS.

Fig.~\ref{fig:latency_latency}(c) shows the average latency for ten IoT devices. At 1{,}000~MIPS, MILP-TO processes all tasks at the IoT devices, with zero latency. At 2{,}000~MIPS, it places four tasks at the ONUs and six at the MS (0.22~ms). The MS hosts most tasks because of its large capacity (38{,}400~MIPS) and short queue, and up to 5{,}000~MIPS the latency stays below 0.34~ms. From 6{,}000~MIPS, the fog tiers are close to full and their queues become long, so MILP-TO sends two to six tasks to the data centre. At 10{,}000~MIPS, the latency is 1.15~ms, 33.3\% below the cloud.

DQL-TO matches MILP-TO at eight of the ten workloads, and its latency is less than 5\% higher at 2{,}000 and 4{,}000~MIPS. From 1{,}000 to 5{,}000~MIPS, QL-TO sends one task to the data centre, and its latency is 0.12--0.29~ms higher. From 6{,}000~MIPS, it is within 0.05~ms of MILP-TO, and it matches MILP-TO at 6{,}000, 8{,}000 and 10{,}000~MIPS.

The latency-optimal placements use more power than the energy-optimal ones. With ten devices at 5{,}000~MIPS, MILP-TO uses 151.7~W under the latency objective and 128.1~W under the energy objective, while the latency falls from 0.45~ms to 0.33~ms. This trade-off motivates the combined objective in Section~\ref{sec:tradeoff}.

\subsection{Energy--Latency Trade-off}
\label{sec:tradeoff}

\begin{figure*}[!t]
\centering
\subfloat[1 IoT device]{\includegraphics[width=0.32\textwidth]{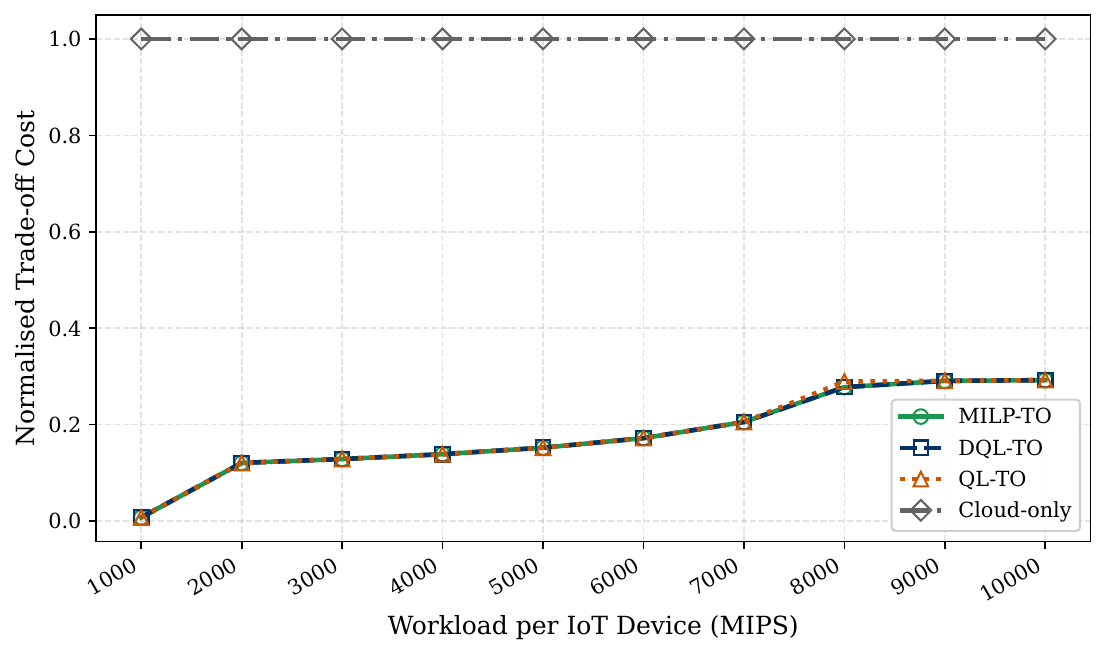}%
\label{fig:tradeoff_1iot}}
\hfil
\subfloat[5 IoT devices]{\includegraphics[width=0.32\textwidth]{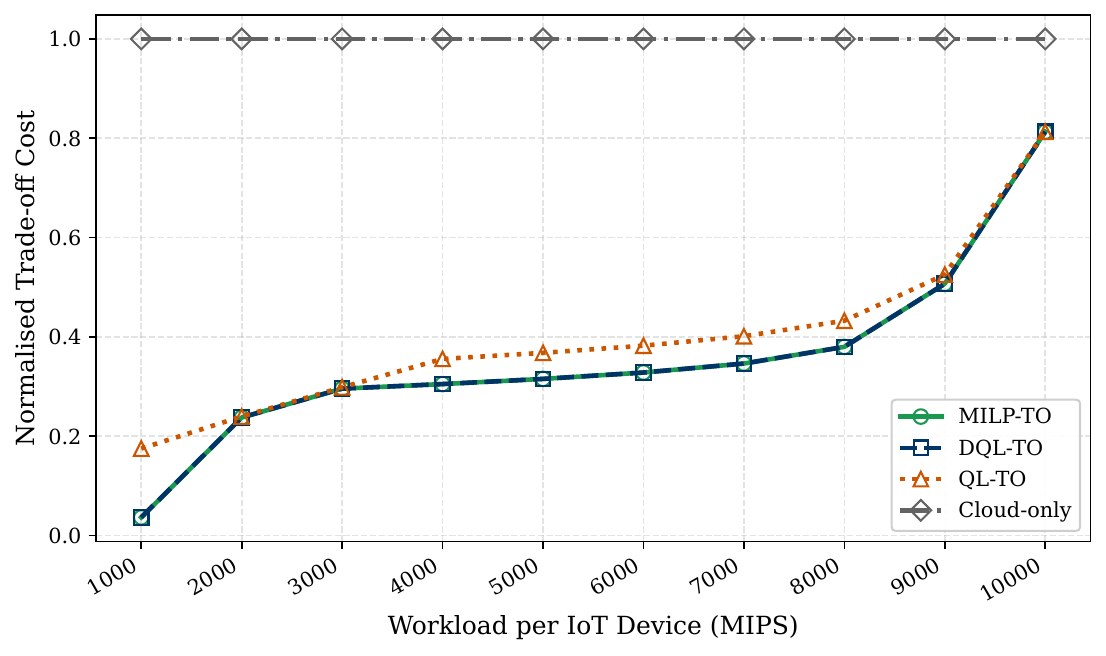}%
\label{fig:tradeoff_5iot}}
\hfil
\subfloat[10 IoT devices]{\includegraphics[width=0.32\textwidth]{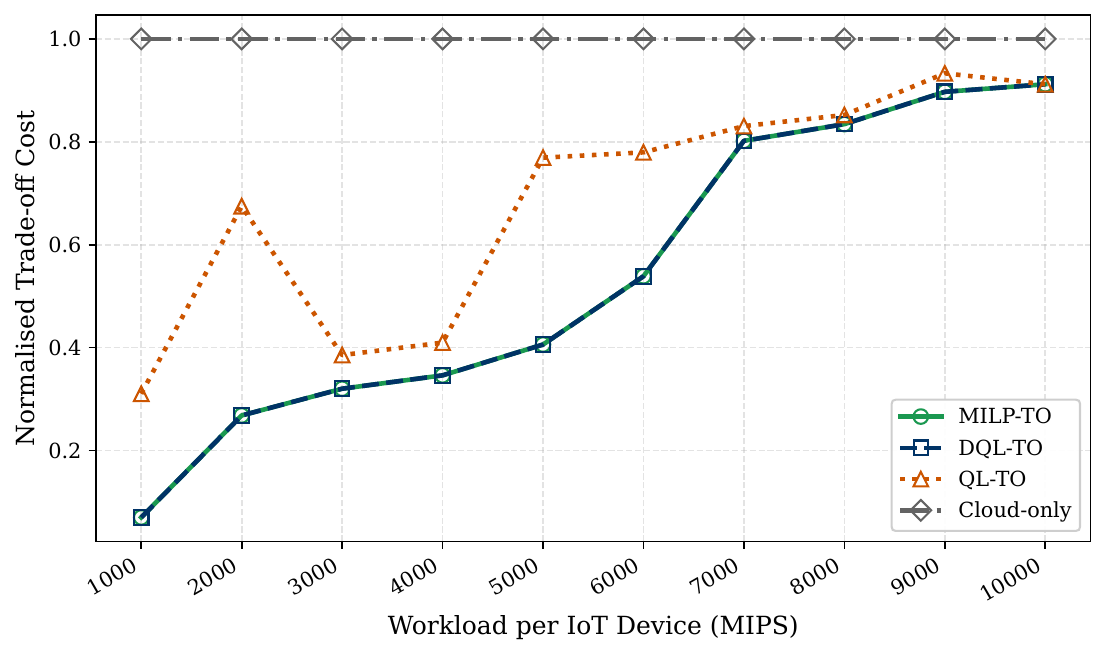}%
\label{fig:tradeoff_10iot}}
\caption{Normalised cost under the trade-off objective, where 1 is the cost of the cloud-only placement.}
\label{fig:tradeoff}
\end{figure*}

This subsection evaluates the energy--latency trade-off objective, which minimises a weighted sum of power consumption and latency. The weights are set to $\alpha = \beta = 0.5$ in~\eqref{eq:MultiObj} and~\eqref{eq:cost}, reflecting equal priority for energy and latency. Fig.~\ref{fig:tradeoff} shows the normalised cost $f_{|SN|}$ of each method. This is the quantity that MILP-TO and the agents minimise, so it gives a fair comparison of the methods. The power and the latency of the optimal trade-off placements are compared with those of the other objectives in Section~\ref{sec:compare}.

Fig.~\ref{fig:tradeoff}(a) shows the cost for a single IoT device. Both agents match MILP-TO at all ten workloads, except QL-TO at 8{,}000~MIPS, where it places the task at the MS and its cost is 4.2\% higher. Up to 8{,}000~MIPS, MILP-TO uses the same placement as under the energy objective. At 9{,}000~MIPS, the queue at the ONU becomes long, and at 10{,}000~MIPS the task no longer fits at the ONU, so MILP-TO places the task at the MS. This uses more power, but it cuts the latency by 86\% compared with the cloud, and the cost stays below 0.3.

Fig.~\ref{fig:tradeoff}(b) shows the results for five IoT devices. At 1{,}000~MIPS, MILP-TO processes all tasks at the IoT devices. At 2{,}000~MIPS, it saves 73.6\% of the power and 78.9\% of the latency compared with the cloud-only placement. DQL-TO matches MILP-TO at all ten workloads. At 1{,}000~MIPS, the cost of QL-TO is almost five times that of MILP-TO, as it processes only one task locally. QL-TO is within 1\% at 2{,}000 and 3{,}000~MIPS. It is 14--17\% higher from 4{,}000 to 8{,}000~MIPS, where it places a task at the OLT instead of the MS, and 4\% higher at 9{,}000~MIPS. At 10{,}000~MIPS, all methods reach the same placement, with three tasks at the MS and two at the data centre.

Fig.~\ref{fig:tradeoff}(c) shows the cost for ten IoT devices. From 1{,}000 to 6{,}000~MIPS, MILP-TO saves 32.8--86.0\% of the power and 59.5--100\% of the latency compared with the cloud-only placement, at the same time. From 7{,}000~MIPS, the fog tiers cannot hold all tasks. MILP-TO then uses 12--16\% more power than the cloud-only placement, but it cuts the latency by 33--52\%, so its cost stays below 0.92. DQL-TO matches MILP-TO at all ten workloads. At 1{,}000~MIPS, the cost of QL-TO is about 4.4 times that of MILP-TO, as it does not process the tasks locally. At 2{,}000~MIPS, it is 2.5 times that of MILP-TO, as QL-TO sends one task to the data centre. QL-TO is 18--20\% higher at 3{,}000 and 4{,}000~MIPS, and 45--90\% higher at 5{,}000 and 6{,}000~MIPS, where it sends two tasks to the data centre. From 7{,}000~MIPS, the gap is at most 4\%. Over the three scenarios, DQL-TO has a lower cost than QL-TO at 19 of the 30 workloads and the same cost at the rest.

Over the ten workloads, the mean gap of DQL-TO to MILP-TO is below 1\% for every objective and scenario, while that of QL-TO is 4--68\% with five and ten devices. Under the latency objective, the workload of 1{,}000~MIPS is left out of the mean, because the latency of MILP-TO is zero there. Over the 90 cases (three objectives, three scenarios and ten workloads), DQL-TO has a lower cost than QL-TO in 47 cases and the same cost in the other 43.

\subsection{Comparison of the Three Objectives}
\label{sec:compare}

\begin{figure*}[!t]
\centering
\subfloat[Total power consumption]{\includegraphics[width=0.48\textwidth]{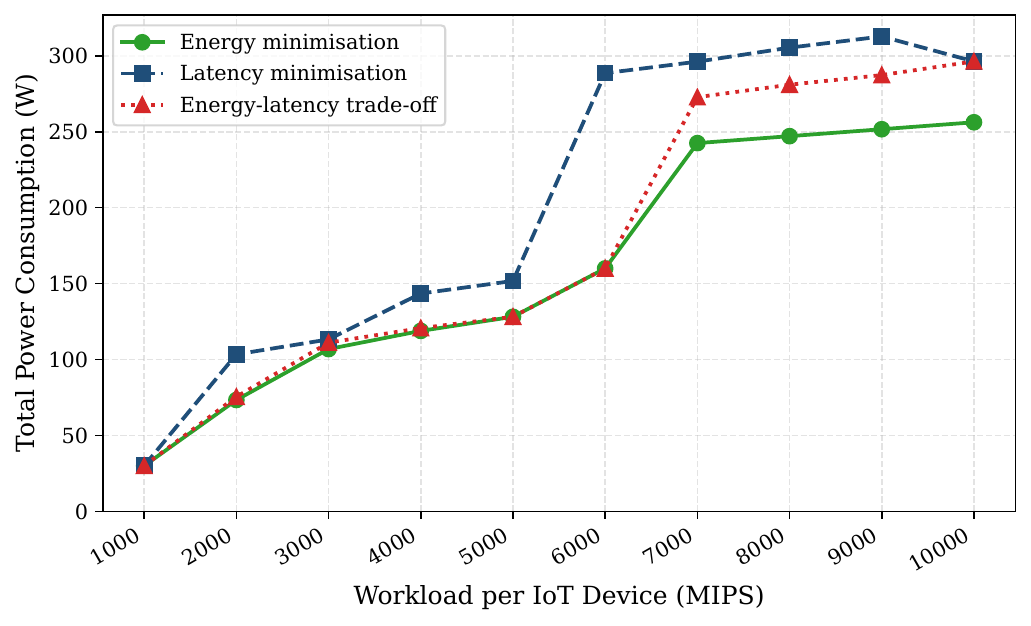}%
\label{fig:compare_power}}
\hfil
\subfloat[Average end-to-end latency]{\includegraphics[width=0.48\textwidth]{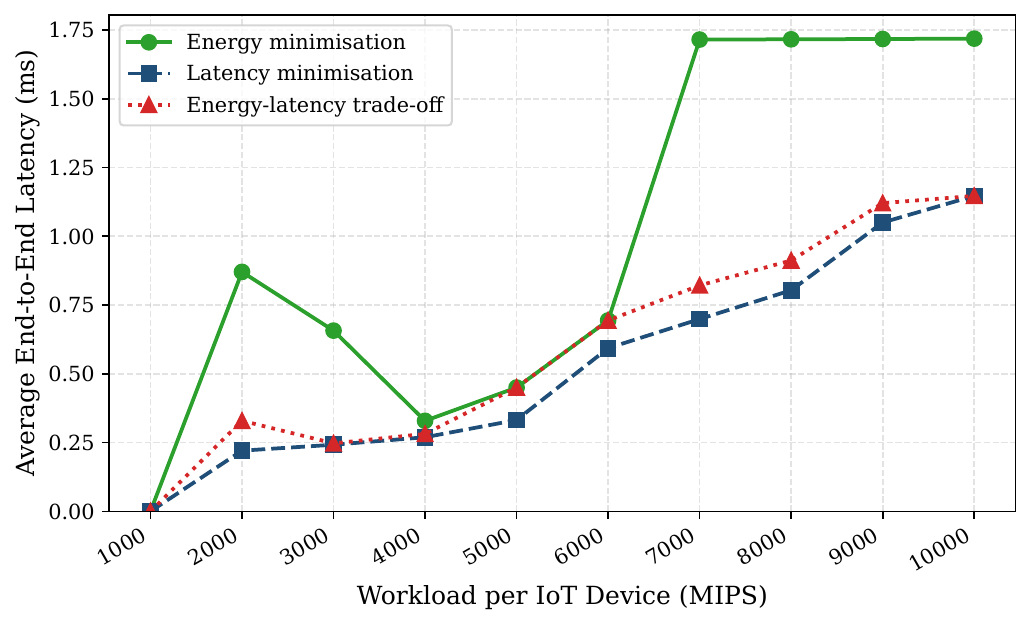}%
\label{fig:compare_latency}}
\caption{Comparison of the three objectives (MILP-TO, 10 IoT devices).}
\label{fig:compare}
\end{figure*}

This subsection compares the three objectives directly, to show how much optimising one metric costs in the other. The optimal solution of MILP-TO is used as the reference, because it shows the true optimum of each objective. The ten-device scenario is shown because it is the only one where the capacity limits matter across the whole workload range.

Fig.~\ref{fig:compare}(a) shows that the latency objective consumes much more power than the energy objective across most workloads. At 6{,}000~MIPS, the latency objective consumes 288.6~W while the energy objective consumes 160.0~W, an 80\% increase for a 15\% reduction in latency. The trade-off objective sits between the two curves at the workloads where the fog capacity allows a real compromise.

Fig.~\ref{fig:compare}(b) shows the mirror pattern for latency. The energy objective allows the latency to grow up to 0.87~ms at 2{,}000~MIPS and 1.72~ms at 10{,}000~MIPS, while the latency objective keeps the latency below 0.34~ms up to 5{,}000~MIPS and reaches 1.15~ms at the highest workload.

The trade-off objective is most useful at low and medium workloads. At 2{,}000~MIPS, it reduces the latency from 0.87~ms (energy objective) to 0.33~ms, a 62\% reduction, while increasing the power by only 3\%. At 3{,}000~MIPS, the latency falls by 62\% for a 4\% power increase. At 7{,}000--9{,}000~MIPS, the trade-off objective sits clearly between the two curves, trading a moderate power increase (about 12--14\%) for a large latency reduction (about 35--52\%). At 5{,}000 and 6{,}000~MIPS, the placements between the energy-optimal and the latency-optimal patterns send a task to the data centre, which adds a large amount of power, so the trade-off objective aligns with the energy objective. At 10{,}000~MIPS, it aligns with the latency objective.

These results show that power consumption and latency usually move in opposite directions. Except at the lowest workload, where local processing minimises both, reducing one increases the other. Where the fog capacity allows it, the trade-off objective finds a placement between the two, with a large reduction in latency for a small increase in power.

% ===================================================================
% Section VI: Conclusion
% ===================================================================

\section{Conclusion}
\label{sec:conclusion}

This paper studied energy- and latency-aware task offloading in a PON-based IoT-fog-cloud network with five processing tiers. A MILP model was developed to minimise the total power consumption, the end-to-end latency, and a weighted sum of both. The model counts the power of the access, metro and core networks under link and processing capacity limits. It gives the optimal placement and serves as a benchmark. However, it needs full knowledge of the network and must be solved again whenever the traffic changes. Two RL agents, QL-TO and DQL-TO, were therefore designed on a sequential MDP, with a reward that compares each placement with cloud-only processing.

The results show that both agents learn capacity-aware placements without solving the MILP. Their gap to the MILP comes from optimality: the MILP is optimal but too complex to run online, while the agents are practical but suboptimal. With one device, both agents match the MILP at all workloads under the energy and latency objectives. With five and ten devices, DQL-TO stays within 1\% of the MILP on average under all three objectives and is never worse than QL-TO, which has a mean gap of 4--68\% because it groups the states into a few bins. Compared with cloud-only processing, DQL-TO saves up to 86\% of the power with ten devices, and at low and medium workloads the trade-off objective saves at least 32\% of the power and 59\% of the latency at the same time. DQL-TO is therefore a practical alternative to the MILP, as it gives near-optimal placements without solving an optimisation model at each decision.

In future work, the processing time on the IoT device will be included in the latency model, and larger networks with different workloads per device will be considered. Each task will also be allowed to be split between local and remote processing, so that the fog capacity is used better.

\bibliographystyle{IEEEtran}
\bibliography{references}

% ===================================================================
% Biographies
% ===================================================================

\begin{IEEEbiographynophoto}{Mohammed A. Alshahrani}
received the M.Sc. degree in computer and electrical engineering from The Catholic University of America, Washington, DC, USA, in 2017. He is a Lecturer with King Khalid University, Abha, Saudi Arabia. Since 2023, he has been working toward the Ph.D. degree with the Department of Engineering, King's College London, London, U.K. His research interests include reinforcement learning, wireless and optical communications, the Internet of Things, and resource allocation in fog and cloud networks.
\end{IEEEbiographynophoto}

\begin{IEEEbiographynophoto}{Ahmad Adnan Qidan}
(Member, IEEE) received the Ph.D. degree in multimedia and communications from the Universidad Carlos III de Madrid, Madrid, Spain, in 2020. He was a Research Fellow with the Institute of Communication and Power Networks, School of Electronic and Electrical Engineering, University of Leeds, U.K., from 2020 to 2023. He is currently a Research Associate with the Department of Engineering, King's College London, U.K. He has contributed to and managed multi-million-pound funded research projects led by King's College London and the University of Leeds. He has supervised over seven Ph.D. students and many M.Sc. students to completion. His research interests include optical and RF wireless cellular networks, interference and spectrum management, mathematical optimization, machine learning, and quantum communication and computing. He is a Technical Program Committee (TPC) Member of the flagship IEEE communications society conferences and a regular reviewer for leading journals. He is an Associate Fellow of the Higher Education Academy (AFHEA), U.K., reflecting his commitment to high-quality teaching and learning in higher education. He was a recipient of the Outstanding Thesis Award from the Universidad Carlos III de Madrid from 2020 to 2021 and the 2020 Ph.D. Thesis Award in Communications from the IEEE Spanish Signal Processing and Communications Society.
\end{IEEEbiographynophoto}

\begin{IEEEbiographynophoto}{Taisir E. H. El-Gorashi}
received the B.S. degree (Hons.) in electrical and electronic engineering from the University of Khartoum, Khartoum, Sudan, in 2004, the M.Sc. degree (Hons.) in photonic and communication systems from the University of Wales, Swansea, U.K., in 2005, and the Ph.D. degree in optical networking from the University of Leeds, Leeds, U.K., in 2010. She is currently a Senior Lecturer (an Associate Professor) with the Department of Engineering, King's College London, London, U.K. Before joining King's College London, she was a Lecturer of optical networks with the School of Electronic and Electrical Engineering, University of Leeds, from 2015 to 2022, and held a post-doctoral research position with the School of Electronic and Electrical Engineering from 2010 to 2014, where she focused on the energy efficiency of optical networks investigating the use of renewable energy in core networks, green data centers, distributed cloud computing, and network virtualization. The energy efficiency techniques developed by her contributed three out of eight carefully chosen core network energy efficiency improvement measures recommended by the GreenTouch consortium, a consortium of 55 leading ICT industry, and academic research organizations, for every operator network worldwide. In 2012, she was a BT Research Fellow, where she studied hybrid wireless optical broadband access networks. Her work led to several invited talks at GreenTouch, Bell Labs, the Optical Network Design and Modeling Conference, the Optical Fiber Communications Conference, the International Conference on Computer Communications, and the EU Future Internet Assembly in collaboration with Alcatel-Lucent and Huawei. She was awarded the IET 2016 Premium Award for Best Paper in \textit{IET Optoelectronics}. She co-chaired multiple times the Green Communication Systems and Networks (GCSN) Symposium in the IEEE Communication Society (ComSoc) flagship conferences, including ICC in 2020 and 2023 and GLOBECOM in 2016 and 2018. She is an Associate Editor of \textit{IET Optoelectronics} and \textsc{IEEE Transactions on Green Communications and Networking}.
\end{IEEEbiographynophoto}

\begin{IEEEbiographynophoto}{Jaafar M. H. Elmirghani}
(Fellow, IEEE) was the Director of the Institute of Communication and Power Networks and a Professor of communication networks and systems with the School of Electronic and Electrical Engineering, University of Leeds, from 2007 to 2022. He joined Leeds in 2007, was a Full Professor and the Chair of optical communications with the University of Wales, Swansea, from 2000 to 2007. He is currently the Director of the Technology, Research and Innovation, Neom, and a Professor of communication networks and systems with King's College London. He has given over 120 invited and keynote talks. He has provided outstanding leadership in a number of large research projects, secured over 50 million in grants. He was PI of the six million EPSRC Intelligent Energy Aware Networks (INTERNET) Programme Grant from 2010 to 2016. He has published over 600 technical articles and supervised over 75 Ph.D. students. His research interests include energy efficiency, optical wireless systems, optimization, machine learning, cloud, and fog computing. He is a fellow of IET and the Institute of Physics. He was elected as a fellow of IEEE for ``Contributions to Energy-Efficient Communications'' in 2021. He received the IEEE Communications Society 2005 Hal Sobol Award for exemplary service to meetings and conferences, the IEEE Communications Society 2005 Chapter Achievement Award, the University of Wales Swansea inaugural ``Outstanding Research Achievement Award'' in 2006, the IEEE Communications Society Signal Processing and Communication Electronics Outstanding Service Award in 2009, the IEEE Comsoc Transmission, Access, and Optical Systems Outstanding Service Award for the Recognition of ``Leadership and Contributions to the Area of Green Communications'' in 2015, the GreenTouch 1000x Award for ``Pioneering Research Contributions to the Field of Energy Efficiency in Telecommunications'' in 2015, the IET 2016 Premium Award for Best Paper in \textit{IET Optoelectronics} and shared the 2016 Edison Award in the Collective Disruption category with a team of six from GreenTouch for their joint work on the GreenMeter, and the IEEE Communications Society Transmission, Access, and Optical Systems Technical Committee Outstanding Technical Achievement Award for outstanding contributions to the ``Energy Efficiency of Optical Communication Systems and Networks'' in 2020. In 2019, he was named among the top 2 worldwide by citations in Scopus (Elsevier) and Stanford University database, named ever since. He has been the Co-Chair of the IEEE Sustainable ICT initiative, a pan-IEEE Societies initiative responsible for Green ICT activities across IEEE since 2012. He was an Area Editor of \textsc{IEEE Journal on Selected Areas in Communications} series on Machine Learning for Communications. His work led to five IEEE standards with a focus on cloud and fog computing and energy efficiency, where he also heads the work group responsible for IEEE P1925.1, IEEE P1926.1, IEEE P1927.1, IEEE P1928.1, and IEEE P1929.1 standards; this resulted in significant impact through industrial and academic uptake. He is/has been on the Technical Programme Committee of 43 IEEE ICC/GLOBECOM Conferences from 1995 to 2022, including 21 times as the Symposium Chair. He is the PI of the EPSRC 6.6m Terabit Bidirectional Multi-User Optical Wireless System (TOWS) for 6G LiFi from 2019 to 2025.
\end{IEEEbiographynophoto}

\EOD

\end{document}